\documentclass[journal=jctcce,manuscript=article]{achemso}

\usepackage[T1]{fontenc}
\usepackage[utf8]{inputenc}
\usepackage{lmodern}
\usepackage{amsmath,amssymb,amsthm,mathtools}
\usepackage{booktabs}
\usepackage{graphicx}
\usepackage{xcolor}
\usepackage{microtype}
\usepackage{hyperref}

\hypersetup{
  colorlinks=true,
  linkcolor=blue!60!black,
  citecolor=blue!60!black,
  urlcolor=blue!60!black,
  pdfauthor={Zeyu Jia},
  pdftitle={Equilibrium Transfer Entropy and Calibrated Simplicial Hodge Diagnostics for Protein Allostery},
  pdfcreator={LaTeX with achemso},
  pdfproducer={pdfTeX}
}

\newtheorem{theorem}{Theorem}
\newtheorem{proposition}[theorem]{Proposition}

\author{Zeyu Jia}
\email{jiazeyu@tju.edu.cn}
\affiliation[Tianjin Medical University]{Tianjin Medical University, Tianjin 300070, China}
\alsoaffiliation[Tianjin University]{Tianjin University, Tianjin 300072, China}

\title{Equilibrium Transfer Entropy and Calibrated Simplicial Hodge Diagnostics for Protein Allostery}

\selectfont
\begin{document}

\begin{abstract}
Directional transfer entropy networks and combinatorial Hodge decompositions are widely applied to infer protein allosteric pathways from equilibrium models and molecular dynamics trajectories, yet their behavior under microscopic detailed balance remains poorly calibrated. We prove that single-lag Gaussian net transfer entropy collapses into an acyclic conductance-weighted relaxation gradient on positive-conductance contact graphs without improving distal binding free-energy prediction beyond transfer-entropy-free Poisson geometry, while reversible barrier-gating Markov rings sustain pure simplicial curl or cavity harmonic flow with zero residue net outflow. To separate cyclic gating from trajectory noise in replicated simulations, we introduce an orthogonal conductance decomposition in Euclidean flux space, a moment-matched acyclic null, a minimum cycle-breaking flux fraction, and fixed-significance testing of replicated triangle-circulation consistency. Calibrations on KRAS and deduplicated explicit-solvent trajectories across ATLAS and mdCATH explain apparent torsional residuals through active-subcomplex geometry and proxy mismatch while finding no consistent cohort-level excess cyclic circulation over submicrosecond windows.
\end{abstract}

\section{Introduction}

Understanding how conformational perturbations propagate between distal protein sites remains a central problem in statistical mechanics and computational biophysics\cite{faure2022doubledeepms,weng2024kras,huang2026cas9}. Information-theoretic network models have moved beyond undirected correlations toward directional pairwise transfer entropy (TE)\cite{schreiber2000te,barnett2009granger,kamberaj2009causality}. These methods aim to distinguish allosteric signal broadcasters from receivers directly from equilibrium fluctuations\cite{hacisuleyman2017gnm,hacisuleyman2017ubiquitin,haliloglu2022allostery}. Recent methodological advances include scalable toolkits for directional transfer entropy in molecular dynamics (MD) trajectories such as \texttt{TEntroPy}\cite{yovanno2026tentropy}, alongside spectral Laplacian comparisons of allosteric graphs\cite{shi2026graphs}. Combinatorial Hodge theory further decomposes pairwise net TE flows into irrotational gradient potentials, local triangle curl, and harmonic circulations around structural cavities\cite{jiang2011hodgerank,lim2020hodge,hacisuleyman2026hodge}.

A notable empirical pattern has emerged from equilibrium dynamic Gaussian network models (dGNM)\cite{hacisuleyman2026hodge,hacisuleyman2026alphabet,hacisuleyman2026pathways}. When combinatorial Hodge decomposition is applied to pairwise Gaussian net TE on protein contact graphs, roughly 98\% of the edge flow resides in the gradient subspace\cite{hacisuleyman2026hodge}. This dominance has been interpreted as evidence for a predominantly hierarchical signaling architecture from sources to sinks\cite{hacisuleyman2026alphabet,hacisuleyman2026pathways}. In contrast, atomistic MD studies in explicit solvent emphasize contact clusters, cryptic pockets, rotamer switching, and barrier crossing across conformational substates rather than harmonic gradients\cite{ali2024contact,dorbath2026contact,meller2023pocketminer,huang2026cas9}. Reconciling these views raises a foundational question in statistical mechanics\cite{chennubhotla2007signal,spinney2016arrow,lynn2021broken}. When microscopic detailed balance holds and steady probability currents vanish identically, what topological structures can pairwise net TE actually sustain?

Here we resolve this question through two linked contributions. First, we establish a conditional \emph{equilibrium dichotomy} governing pairwise information topology. In symmetric harmonic Gaussian networks, detailed balance enforces symmetry of the lagged covariance matrix, forcing single-lag net TE into an exact secant-conductance representation driven by residue autocorrelation decay. Whenever edge conductances remain positive, as observed on globular protein cores and over 99.9\% of edges in three-dimensional random geometric graphs, net TE collapses into an acyclic conductance-weighted relaxation gradient (a graph coboundary) that generates prominent broadcaster or receiver rankings without signaling hierarchy. At the same time, we construct an explicit six-node Kirchhoff counterexample showing that detailed balance alone does not enforce positivity on arbitrary graphs, so an isolated directed 3-cycle cannot by itself exclude equilibrium harmonic dynamics. Conversely, microscopic detailed balance does not forbid cyclic information flow: exact reversible Markov processes governed by anharmonic barrier gating maintain zero entropy production and zero Gaussian TE while generating pure simplicial curl or cavity harmonic circulation with vanishing residue net outflow, leaving them invisible to broadcaster rankings\cite{yovanno2026tentropy}.

Second, we develop a calibrated simplicial Hodge diagnostic framework for replicated atomistic MD trajectories. Applying unweighted Hodge decomposition directly to discrete torsional or contact TE introduces four distinct sources of confounding: inactive residues create artificial zero edges, heterogeneous edge conductances distort linear projections, finite windows introduce nonstationary drift, and unsigned quadratic node energies accumulate topological bias. Simultaneously, rescaling noisy edge fluxes by inverse square-root conductances amplifies estimation noise on weakly coupled edges. Our framework restricts analysis to the active subcomplex and projects flows orthogonally within Euclidean flux space without amplifying weak edges, verified against leave-pair-out cross-fitted conductances and denominator-free linear covariance tests. We pair this decomposition with time-reversal symmetrization, a moment-matched acyclic null model calibrated by empirical Bayes, a globally optimal mixed-integer linear programming (MILP) solver for the minimum cycle-breaking flux fraction (feedback-arc residual), and fixed-significance testing of replicated triangle-circulation consistency (Condorcet vorticity). Stress benchmarks on KRAS show that replicated triangle vorticity maintains controlled Type~I error and gains statistical power monotonically under residue-correlated noise where exact cycle-breaking flux contrasts turn conservative. Evaluations across deduplicated ATLAS\cite{vandermeersche2024atlas} and mdCATH\cite{mirarchi2024mdcath} trajectory cohorts separate apparent torsional residuals into geometric and proxy-mismatch artifacts while finding no cohort-level excess cyclic circulation across submicrosecond equilibrium windows.

\section{Theory and Methods}

\subsection{Simplicial Contact Complex and Pairwise Transfer Entropy}

From a protein structure or trajectory ensemble on $N$ residues, we build a clique simplicial complex $\mathcal{K} = (V, E, \mathcal{T})$ over the undirected residue contact graph\cite{jiang2011hodgerank,lim2020hodge,schaub2020random}. Each oriented edge $e=(i,j)\in E$ with $i<j$ connects contacting residues, and each oriented triangle $t=(i,j,k)\in \mathcal{T}$ with $i<j<k$ represents a mutually contacting residue triad. The discrete gradient operator $G \in \mathbb{R}^{|E|\times N}$ maps residue potentials $\phi\in\mathbb{R}^N$ to edge differences $(G\phi)_{(i,j)} = \phi_j - \phi_i$. The curl operator $C \in \mathbb{R}^{|\mathcal{T}|\times |E|}$ maps skew-symmetric edge flows $f\in\mathbb{R}^{|E|}$ to triangle circulations $(Cf)_{(i,j,k)} = f_{(i,j)} + f_{(j,k)} - f_{(i,k)}$, whose composition with $G$ vanishes identically.

For a stationary trajectory $\{X_i(t)\}_{i=1}^N$ at positive lag $\tau$, pairwise Schreiber transfer entropy is $T_{i\to j}(\tau) = I(X_j(t+\tau); X_i(t) \mid X_j(t))$\cite{schreiber2000te}. Subtracting reverse transfer defines the net edge flow $J_{ij}(\tau) = T_{i\to j}(\tau) - T_{j\to i}(\tau)$. Summing net flow across all residue pairs gives the global broadcaster score $b_i^{\mathrm{all}} = \sum_{j\neq i} J_{ij}(\tau)$ adopted in directional TE pipelines\cite{yovanno2026tentropy,hacisuleyman2026alphabet}. Restricting the sum to contact edges yields the graph divergence $b^{\mathrm{contact}} = -G^\top f$. Unweighted Euclidean Hodge decomposition splits any edge flow orthogonally into $f = f_{\mathrm{grad}} + f_{\mathrm{curl}} + f_{\mathrm{harm}}$\cite{jiang2011hodgerank,lim2020hodge}. Here $f_{\mathrm{grad}} = G\phi$ with least-squares potential $\phi = (G^\top G)^+ G^\top f$, $f_{\mathrm{curl}} = C^\top (CC^\top)^+ Cf$ is local curl, and $f_{\mathrm{harm}} \in \ker(G^\top)\cap\ker(C)$ spans cavities of dimension $\beta_1(\mathcal{K})$. The unweighted non-gradient energy fraction is $\eta_{\mathrm{non\text{-}grad}}(f) = (\|f_{\mathrm{curl}}\|_2^2 + \|f_{\mathrm{harm}}\|_2^2)/\|f\|_2^2$.

\subsection{Equilibrium Transfer-Entropy Dichotomy}

We first analyze pairwise Gaussian TE on an equilibrium harmonic network governed by a symmetric positive semidefinite Kirchhoff Laplacian $\Gamma = \sum_{k=2}^N \lambda_k \mathbf{u}_k \mathbf{u}_k^\top$ with trivial kernel $\operatorname{span}\{\mathbf{1}\}$. Under overdamped Ornstein--Uhlenbeck thermal fluctuations, the lagged covariance $C_{ij}(\tau) = \sum_{k=2}^N \lambda_k^{-1} u_{ki} u_{kj} e^{-\lambda_k \tau}$ satisfies exact symmetry $C_{ij}(\tau) = C_{ji}(\tau)$. We define the normalized equal-time and lagged correlations $r_{ij} = C_{ij}(0)/(C_{ii}(0)C_{jj}(0))^{1/2}$ and $s_{ij}(\tau) = C_{ij}(\tau)/(C_{ii}(0)C_{jj}(0))^{1/2}$. We further write $\delta_{ij}(\tau) = s_{ij}(\tau) - r_{ij}$ for the off-diagonal decay remainder and $\rho_i(\tau) = C_{ii}(\tau)/C_{ii}(0) \in (0,1)$ for the autocorrelation of residue $i$. Physically, the monotonic transform $\psi_i = \frac{1}{2}(1-\rho_i(\tau))/(1+\rho_i(\tau))$ measures single-residue local relaxation speed, increasing from slow, flexible surface loops to fast, tightly packed core sites.

\begin{theorem}[Detailed-Balance Single-Variable Identity and Conditional Coboundary Collapse]
\label{thm:dgnm_collapse}
Consider a connected undirected contact graph $(V,E)$ on $N\ge 3$ vertices with symmetric Kirchhoff equilibrium dynamics ($C(\tau)=C(\tau)^\top$) and nondegenerate contact edges satisfying $|r_{ij}| < 1$.
\begin{enumerate}
  \item[(i)] \textbf{Time-reversal invariance, single-argument identity, and exact secant form:} Pairwise single-lag Gaussian TE depends on residue dynamics exclusively through the target autocorrelation $\rho_j(\tau)$,
  \begin{equation}
    T_{i\to j}(\tau) = F_{ij}\!\big(\rho_j(\tau)\big) \equiv -\frac{1}{2}\ln\!\left(1 - \frac{\big(s_{ij}(\tau) - r_{ij}\rho_j(\tau)\big)^2}{(1-r_{ij}^2)(1-\rho_j(\tau)^2)}\right),
    \label{eq:single_arg_te}
  \end{equation}
  with $F_{ij} \equiv F_{ji}$. Letting $\psi(\rho) = \frac{1}{2}(1-\rho)/(1+\rho)$ and $h_{ij}(\psi) = F_{ij}\big((1-2\psi)/(1+2\psi)\big)$, net flux obeys the exact secant representation $J_{ij}(\tau) = h_{ij}(\psi_j) - h_{ij}(\psi_i) \equiv g_{ij}^{\mathrm{sec}}(\tau)(\psi_j - \psi_i)$, is strictly even under path time reversal ($J_{ij}^\Theta \equiv J_{ij}$), and vanishes identically whenever $\rho_i(\tau)=\rho_j(\tau)$.
  \item[(ii)] \textbf{Conditional positive-conductance domain and midpoint expansion:} Expanding around $\delta_{ij}(\tau)=0$ or symmetrically around $\bar{\psi}_{ij} = \frac{1}{2}(\psi_i+\psi_j)$ yields
  \begin{equation}
    J_{ij}(\tau) = g_{ij}^{(0)}(\psi_j - \psi_i) + \varepsilon_{ij}^{(0)}(\tau) = g_{ij}^{\mathrm{mid}}(\tau)(\psi_j - \psi_i) + \frac{1}{24}h_{ij}'''(\xi_{ij})(\psi_j-\psi_i)^3,
    \label{eq:coboundary_expansion}
  \end{equation}
  where $g_{ij}^{(0)} = r_{ij}^2/(1-r_{ij}^2) \ge 0$ (strictly positive iff $r_{ij}\neq 0$), $\varepsilon_{ij}^{(0)}(\tau) = O(\tau/N,\tau^2)$ on bounded-degree contact graphs, and $g_{ij}^{\mathrm{mid}}(\tau) = h_{ij}'(\bar{\psi}_{ij})$. Along any edge, $h_{ij}'(\psi) > 0$ holds iff $(s_{ij}(\tau)-r_{ij}\rho(\psi))(s_{ij}(\tau)\rho(\psi)-r_{ij}) < 0$. Whenever every contact edge satisfies $g_{ij}^{\mathrm{sec}}(\tau) > 0$, $J(\tau) = D_{g^{\mathrm{sec}}}G\psi$ is a strictly positive-conductance coboundary and a directed acyclic graph (DAG).
  \item[(iii)] \textbf{Unweighted bound and conductance collapse:} For any scalar function $H(\boldsymbol{\rho})$ and $c\in\mathbb{R}$, the unweighted non-gradient share obeys $\eta_{\mathrm{non\text{-}grad}}(J) \le \|J - c G H(\boldsymbol{\rho})\|_2^2 / \|J\|_2^2$. With diagonal positive conductance matrix $D_g = \operatorname{diag}(g)$, under either cochain inner product $\langle u,v\rangle_g = u^\top D_g v$ on $D_g^{-1}J$ or flux-space $L^2$ projection onto $\operatorname{im}(D_g G)$, any exact coboundary $D_g G\psi$ has zero curl and harmonic components. The unweighted dGNM potential $\phi^{\mathrm{dGNM}}$ obeys the TE-free structure-derived graph-Poisson equation $(G^\top G)\phi^{\mathrm{dGNM}} \approx G^\top D_{g^{(0)}} G\psi$.
\end{enumerate}
\end{theorem}

Equation~\eqref{eq:coboundary_expansion} clarifies both why unweighted Hodge decomposition assigns nearly all dGNM flux on globular proteins to a gradient potential and where that collapse has a strict applicability boundary. On positive-conductance contact graphs, because $(G\phi)_{(i,j)} = \phi_j - \phi_i$ reverses the conventional $-\nabla\phi$ sign, net flux $J_{ij} \propto \psi_j - \psi_i$ runs toward faster-relaxing neighbors. Solvent-exposed loop residues of low contact degree exhibit slower autocorrelation decay, smaller $\psi_i$, negative potentials $\phi_i < 0$, and positive net outflow $b_i > 0$ that mimic signal broadcasters, whereas buried core residues relax faster ($\phi_j > 0$, $b_j < 0$) and appear as receivers. Dispersion in edge conductances $g_{ij}$ generates the small remaining unweighted residual. However, detailed balance alone does not guarantee $g_{ij}^{\mathrm{sec}}(\tau) > 0$ on arbitrary connected graphs: on the six-node unit-weight Kirchhoff graph $V=\{0,\dots,5\}, E=\{02,03,04,12,13,23,35\}$, zero-sum covariance recoil drives $g_{02}^{\mathrm{sec}} < 0$ and $g_{23}^{\mathrm{sec}} < 0$, creating a strict directed 3-cycle $0\to 3\to 2\to 0$ at both the default median $1/e$ lag ($\tau \approx 0.538$) and fixed $\tau = 0.5$ (Supporting Information Table~S1). Observing an isolated directed 3-cycle therefore does not by itself rule out equilibrium harmonic dynamics. Complete proofs of Theorems~\ref{thm:dgnm_collapse} and \ref{thm:gating_rings} and Proposition~\ref{prop:calibration} appear in Section~S1 of the Supporting Information.

Microscopic detailed balance nevertheless permits cyclic information flow once anharmonic barrier gating breaks Gaussian factorizability. In physical terms, an upstream side chain or loop can symmetrically modulate a neighbor's kinetic transition-state barrier ($\Delta G^\ddagger$) without shifting its equilibrium well depths ($\Delta G^\circ = 0$), preserving Boltzmann state occupancies and zero entropy production while creating directional waiting-time correlations around closed conformational rings.

\begin{theorem}[Pure Simplicial Curl and Harmonic Circulation Under Strict Detailed Balance]
\label{thm:gating_rings}
Consider a continuous-time reversible Markov chain on $N$ discrete conformational states $\mathbf{q}\in\mathcal{A}^N$ with uniform equilibrium density $\pi(\mathbf{q})=|\mathcal{A}|^{-N}$ and single-coordinate flip rates $\gamma(q_{k-1})$ modulated symmetrically by the state of predecessor $k-1$ without altering the equilibrium free energy of coordinate $k$ (so $\Pi Q = Q^\top\Pi$ and $\dot{S}_{\mathrm{prod}} = 0$).
\begin{enumerate}
  \item[(a)] On a 4-state binary gating pair ($\mathcal{A}=\{0,1\}$, rates $\gamma > 0$ on $q_1$ and $\gamma(q_1)\in\{\gamma_0,\gamma_1\}$ with $0 < \gamma_0 < \gamma_1$ on $q_2$), there exists at least one autonomous flip rate $\gamma^*(\tau) \in (\gamma_0, \gamma_1)$ such that $\rho_1(\tau;\gamma^*)=\rho_2(\tau;\gamma^*)$ and $C_{12}(\tau)\equiv 0$ (zero Gaussian TE), yet discrete Schreiber TE satisfies $T_{2\to 1}(\tau)\equiv 0$ and $T_{1\to 2}(\tau) > 0$ for all $\tau > 0$.
  \item[(b)] On a $\mathbb{Z}_m$ symmetric 3-state rotamer gating ring ($\mathcal{A}=\{-1,0,+1\}$ modeling $\{g^-,t,g^+\}$, where $\gamma(q_{k-1})$ depends solely on $|q_{k-1}|$), independent sign-reflection invariance forces $C_{ij}(\tau)\equiv 0$, $T_{i\to j}^{\mathrm{Gauss}}(\tau)\equiv 0$, and $\rho_0(\tau)=\dots=\rho_{m-1}(\tau)$ identically for all $\tau \ge 0$. Because direct one-hop gating $k-1\to k$ enters at $O(\tau)$ whereas indirect reverse coupling traverses $m-1\ge 2$ hops at $O(\tau^{m-1})$, discrete net TE yields uniform cyclic flow $J_{k,k+1}(\tau) = J_0(\tau) > 0$ for all sufficiently small $\tau > 0$. Its Hodge decomposition is 100\% pure simplicial curl for $m=3$ ($\beta_1=0$) and 100\% pure cavity harmonic flow for chordless $m\ge 4$ ($\beta_1=1$), while all node-level net outflows vanish identically ($\sum_j J_{ij} = 0$).
\end{enumerate}
\end{theorem}

\subsection{Noise-Calibrated Simplicial Hodge and Weight-Invariant Cycle Diagnostics}

Applying Theorems~\ref{thm:dgnm_collapse} and \ref{thm:gating_rings} to $K$ independent atomistic MD replicates $f^{(r)} = \mu + \epsilon^{(r)}$ requires controlling four confounding mechanisms simultaneously. These mechanisms comprise artificial zero edges on inactive residues, heterogeneous edge conductances, nonstationary drift in finite windows, and noise amplification on weakly coupled edges.

First, for each discrete torsional or contact channel, we restrict the contact complex to the induced subcomplex of active residues $\mathcal{K}_{\mathrm{act}} = \mathcal{K}[V_{\mathrm{act}}]$. This active subcomplex retains residues whose minor state occupancy reaches at least $p_{\min} = 0.01$, along with their mutually incident edges and triangles. Sensitivity across $p_{\min} \in \{0.0, 0.01, 0.05\}$ is verified in our benchmark protocol. Second, to remove nonstationary drift while preserving reversible circulation, we reverse frame order as $\tilde{\mathbf{q}}(t) = \mathbf{q}(-t)$ to obtain $J^{\mathrm{rev}}$ and split each flux under path reversal,
\begin{align}
  J^{\mathrm{sym}} &= \frac{1}{2}\big(J^{\mathrm{fwd}} + J^{\mathrm{rev}}\big), \qquad J^{\mathrm{anti}} = \frac{1}{2}\big(J^{\mathrm{fwd}} - J^{\mathrm{rev}}\big), \nonumber \\
  \delta_\Theta &= \frac{\|J^{\mathrm{anti}}\|_2^2}{\|J^{\mathrm{sym}}\|_2^2 + \|J^{\mathrm{anti}}\|_2^2} \in [0,1].
  \label{eq:time_reversal}
\end{align}
Under microscopic detailed balance, $\delta_\Theta$ approaches zero as trajectory duration $T$ grows even on the cyclic gating rings of Theorem~\ref{thm:gating_rings}, whereas driven irreversible cycles reach unit asymmetry.

Third, rather than rescaling noisy edge flows by $1/\sqrt{g_e}$ in cochain space---which inflates estimation variance on weakly coupled contacts---we project directly within Euclidean flux space and separate three complementary diagnostics. Flux-space linear conductance projection ($\eta_{\mathrm{non\text{-}grad}}^{(g)}$ and $C_{\mathrm{non\text{-}grad}}$) strips static coupling heterogeneity as a descriptive variance decomposition, though misspecified or finite-sample conductance proxies can leak gradient energy into linear residuals. Weight-invariant replicated triangle-circulation consistency ($\kappa_{\mathrm{C3}}$, calibrated against a moment-matched acyclic null at $\alpha = 0.05$) serves as our primary hypothesis test for coherent local curl without relying on edge weights. Finally, the exact MILP minimum cycle-breaking flux fraction ($\eta_{\mathrm{pos\text{-}cob}}$) measures global distance from acyclicity across cycles of any length.

\begin{proposition}[Flux-Space Conductance Decomposition and Scale-Free Cycle Invariants]
\label{prop:calibration}
Let $\mathcal{K}_{\mathrm{act}}=(V,E,\mathcal{T})$ carry replicate edge flows $f^{(r)} = \mu + \epsilon^{(r)} \in \mathbb{R}^{|E|}$ ($r=1,\dots,K$) and strictly positive symmetric conductances $g \in \mathbb{R}_{>0}^{|E|}$ ($D_g = \operatorname{diag}(g)$).
\begin{enumerate}
  \item[(i)] \textbf{Unit-norm flux-space $L^2$ decomposition:} Since $(D_g G)^\top (D_g^{-1} C^\top) = (CG)^\top = 0$, the flux space $\mathbb{R}^{|E|}$ splits orthogonally into
  \begin{equation}
    \mathbb{R}^{|E|} = \underbrace{\operatorname{im}(D_g G)}_{\mathcal{G}_g:\ \text{conductance gradient}} \;\oplus_\perp\; \underbrace{\operatorname{im}(D_g^{-1} C^\top)}_{\mathcal{C}_g:\ \text{dual curl}} \;\oplus_\perp\; \underbrace{\big(\ker(G^\top D_g)\cap\ker(CD_g^{-1})\big)}_{\mathcal{H}_g:\ \text{harmonic}},
    \label{eq:flux_l2}
  \end{equation}
  with dimensions $(\operatorname{rank} G, \operatorname{rank} C, \beta_1(\mathcal{K}_{\mathrm{act}}))$. Its orthogonal projectors $P_{\mathrm{grad}}^{(g)}$, $P_{\mathrm{curl}}^{(g)}$, and $P_{\mathrm{harm}}^{(g)}$ satisfy $\|P_\bullet^{(g)}\|_2 \le 1$ (equal to $1$ on any nontrivial subspace); $P_{\mathrm{grad}}^{(g)}$ preserves every conductance gradient $D_g G\psi$ while $P_{\mathrm{curl}}^{(g)}$ and $P_{\mathrm{harm}}^{(g)}$ annihilate it identically, and the three components conserve $\langle f^{(r)}, f^{(r')}\rangle_{L^2}$.
  \item[(ii)] \textbf{Feedback-arc identity and Condorcet vorticity:} For any nonzero flow $J$, the infimum positive-conductance coboundary residual equals the minimum weighted feedback-arc fraction,
  \begin{equation}
    \eta_{\mathrm{pos\text{-}cob}}(J) := \inf_{w\in\mathbb{R}_{>0}^{|E|},\, \psi\in\mathbb{R}^{|V|}} \frac{\|J - D_w G\psi\|_2^2}{\|J\|_2^2} = \min_{\pi\in S_{|V|}} \frac{\sum_{e=(u\to v):\,\pi(u)>\pi(v)} J_e^2}{\|J\|_2^2},
    \label{eq:feedback_arc}
  \end{equation}
  vanishing for every nonnegative-conductance gradient ($w_e \ge 0$) and equaling $1/m$ on symmetric $\mathbb{Z}_m$ rings. On each oriented triangle $t=(i,j,k)\in \mathcal{T}$ ($i<j<k$), define the cycle indicator $\chi_t^{(r)} \in \{-1,0,+1\}$ to equal $+1$ for a directed 3-cycle $i\to j\to k\to i$ ($f_{(i,j)}^{(r)}>0, f_{(j,k)}^{(r)}>0, f_{(i,k)}^{(r)}<0$), $-1$ for the reversed 3-cycle $i\to k\to j\to i$, and $0$ for transitive triads. The pairwise Condorcet vorticity covariance
  \begin{equation}
    \kappa_{\mathrm{C3}} := \frac{1}{\binom{K}{2}|\mathcal{T}|}\sum_{1\le r<r'\le K}\sum_{t\in \mathcal{T}}\chi_t^{(r)}\chi_t^{(r')}
    \label{eq:kappa_c3}
  \end{equation}
  is invariant to positive edge rescaling, vanishes on noiseless acyclic gradients, has zero expectation under sign-symmetric white noise, and decays in variance at rate $O(1/K)$.
  \item[(iii)] \textbf{Signed linear unbiasedness versus unsigned and ratio biases:} Under isotropic white noise $\epsilon^{(r)}\sim(0,\sigma^2 I_{|E|})$ with zero latent curl ($P_{\mathrm{curl}}\mu = \mathbf{0}$), unsigned node curl energy $E_{\mathrm{curl},i}^{(r)} := \frac{1}{2}\sum_{e\ni i}(f_{\mathrm{curl},e}^{(r)})^2$ has positive expectation $\mathbb{E}[E_{\mathrm{curl},i}^{(r)}] = \frac{\sigma^2}{2}\sum_{e\ni i}(P_{\mathrm{curl}})_{ee}$, whereas signed linear projections $f_\bullet^{(g,r)} = P_\bullet^{(g)} f^{(r)}$ under fixed $g$ have zero noise mean and exact unnormalized cross-replicate expectation $\mathbb{E}[\langle f_{\mathrm{curl}}^{(g,r)}, f_{\mathrm{curl}}^{(g,r')}\rangle_{L^2}] = \|P_{\mathrm{curl}}^{(g)}\mu\|_2^2$ ($r\neq r'$).
\end{enumerate}
\end{proposition}

We define the conductance collapse ratio as $\eta_{\mathrm{non\text{-}grad}}(J) /\allowbreak \eta_{\mathrm{non\text{-}grad}}^{(g)}(J)$, where $\eta_{\mathrm{non\text{-}grad}}^{(g)}(J) = (\|P_{\mathrm{curl}}^{(g)}J\|_2^2 + \|P_{\mathrm{harm}}^{(g)}J\|_2^2) /\allowbreak \|J\|_2^2$ denotes the conductance-projected flux-space $L^2$ non-gradient share. In practice, we evaluate $\eta_{\mathrm{pos\text{-}cob}}(J)$ to global optimality by binary MILP, avoiding local heuristic stalling (Section~S1.3 and Table~S1). From $K$ replicates, we define mean replicate flux energy $\overline{E}_{\mathrm{rep}} = \frac{1}{K}\sum_{r=1}^K \|f^{(r)}\|_2^2$ and cross-replicate covariance $C_{\mathrm{obs}}^{\mathrm{tot}} = \binom{K}{2}^{-1}\sum_{1\le r<r'\le K}\allowbreak\langle f^{(r)}, f^{(r')}\rangle_{L^2}$, with shared-energy ratio $r_{\mathrm{SNR}} = C_{\mathrm{obs}}^{\mathrm{tot}} / \overline{E}_{\mathrm{rep}}$. To remove within-replicate noise floors, we evaluate the denominator-free cross-replicate non-gradient covariance $C_{\mathrm{non\text{-}grad}} = \binom{K}{2}^{-1}\sum_{1\le r<r'\le K}\allowbreak\big(\langle f_{\mathrm{curl}}^{(g,r)}, f_{\mathrm{curl}}^{(g,r')}\rangle_{L^2} + \langle f_{\mathrm{harm}}^{(g,r)}, f_{\mathrm{harm}}^{(g,r')}\rangle_{L^2}\big)$, which is finite-sample unbiased under fixed $g$. For $K \ge 3$ MD replicates, we also compute leave-pair-out cross-fitted conductances $\hat{g}^{(-r,-r')}$ estimated solely from the $K-2$ remaining trajectories so that each projector is statistically independent of $(f^{(r)}, f^{(r')})$.

Across a cohort of $M$ proteins, we summarize flux-space residuals by the equal-protein normalized cross-replicate ratio
\begin{equation}
  \widehat{\eta}_{\mathrm{non\text{-}grad}}^{\mathrm{coh}} = \frac{\sum_{m=1}^{M} C_{\mathrm{non\text{-}grad}}^{(m)} / \overline{E}_{\mathrm{rep}}^{(m)}}{\sum_{m=1}^{M} C_{\mathrm{obs}}^{\mathrm{tot},(m)} / \overline{E}_{\mathrm{rep}}^{(m)}}.
  \label{eq:cohort_ratio}
\end{equation}
Because the numerator aggregates signed cross-replicate covariances rather than squared norms, finite-sample noise around pure gradients can yield small negative percentages in $\widehat{\eta}_{\mathrm{non\text{-}grad}}^{\mathrm{coh}}$; moreover, random denominators introduce finite-sample ratio bias (Section~S1.3 and Table~S1). We therefore report unclipped cohort non-gradient shares strictly as asymptotically consistent descriptive ratios backed by denominator-free cohort-mean $\overline{C}_{\mathrm{non\text{-}grad}} = \frac{1}{M}\sum_{m=1}^{M} C_{\mathrm{non\text{-}grad}}^{(m)}$ tests.

To calibrate trajectory noise, we construct a moment-matched acyclic null model by projecting the replicate mean flow $\bar{f} = \frac{1}{K}\sum_{r=1}^K f^{(r)}$ onto $\mathcal{G}_g$ as $\bar{f}_{\mathrm{grad}} = P_{\mathrm{grad}}^{(g)}\bar{f}$ and rescaling it by $c_{\mathrm{null}} = \sqrt{\max(0, C_{\mathrm{obs}}^{\mathrm{tot}})/\|\bar{f}_{\mathrm{grad}}\|_2^2}$. Adding independent centered Gaussian edge noise with sum-preserving empirical Bayes moderated replicate variances (Section~S1.3) to the acyclic mean $c_{\mathrm{null}}\bar{f}_{\mathrm{grad}} \in \mathcal{G}_g$ matches expected signal covariance and replicate energy across nonnegative-covariance systems, with zero-covariance boundary projection and subset checks detailed in Section~S1.3 and Table~S2. For formal hypothesis testing at fixed significance level $\alpha = 0.05$, we draw $B_{\mathrm{null}} = 199$ independent acyclic-null ensembles per system, evaluate exact plus-one p-values $p_{\mathrm{null}} = (1 + \sum_{b=1}^{199}\mathbb{I}\{\kappa_{\mathrm{C3}}^{(b)} \ge \kappa_{\mathrm{C3}}^{\mathrm{obs}}\})/200 \in [0.005, 1.0]$, and report paired contrasts $\Delta\kappa_{\mathrm{C3}}$ against the 199-draw acyclic-null mean alongside MILP $\Delta\eta_{\mathrm{pos\text{-}cob}}$.

\subsection{Datasets, Coordinate Channels, and Statistical Protocol}

We evaluate the theoretical dichotomy and diagnostic framework across four public benchmarks:
\begin{enumerate}
  \item \textbf{Harmonic Network and Random Geometric Graph Anchors:} We analyze wild-type KRAS under PDB accession \texttt{6GOD} alongside ten oncogenic KRAS crystal variants, with all accessions listed in Data and Software Availability. Each structure is evaluated both on full deposited chain~A using the $7.5\text{ \AA}$ side-chain centroid dGNM cutoff\cite{hacisuleyman2026hodge} and on the uniform catalytic core spanning residues 1--166. We compare these proteins against 200 random geometric graphs in three dimensions, comprising 100 graphs matched to KRAS contact degree and 100 globular domains.
  \item \textbf{Experimental Allosteric Energetics and Allosteric Pockets:} We audit mutational shifts in binding free energy $|\Delta\Delta G_b|$ across four protein families covering nine partner datasets at distal residues satisfying $d_{\mathrm{partner}} > 5.0\text{ \AA}$. Six datasets measure KRAS binding across cocrystal partners alongside KRAS folding stability $|\Delta\Delta G_f|$ from MaveDB\cite{weng2024kras}. The remaining three datasets cover peptide complexes of PSD95-PDZ3 and GRB2-SH3 plus monomeric GB1 masked against its IgG-Fc cocrystal interface\cite{faure2022doubledeepms}, with complete accessions in Data and Software Availability. Structural pocket tests use eight ATLAS proteins deduplicated by PDB and UniProt identifiers and mapped to nonoverlapping AlloSteric Database (ASD) pockets via AlloBench and PASSer\cite{he2024asd2023,maity2025allobench,tian2023passer}. Allosteric hotspots are defined as the top 20\% of distal $|\Delta\Delta G_b|$ sites, while ASD pocket baselines condition on contact degree, $C_{ii}(0)$, the warped relaxation potential $-\psi(\rho_i)^{-1/2}$ reflecting three-dimensional contact coordination and residue burial scaling (Section~S1.1), C$\alpha$ root-mean-square fluctuation (RMSF), and one-hop degree. Incremental predictive value is quantified by partial Spearman correlation ($r_{\mathrm{part}}$), rank-residual AUROC, and five-fold cross validation across contiguous sequence blocks using $B = 2{,}000$ block bootstraps.
  \item \textbf{KRAS Stress Benchmarks:} We evaluate the \texttt{6GOD} core ($N=166$, $|E|=600$, $|\mathcal{T}|=581$) at 15\% signal-to-noise ratio for $K\in\{3,5\}$ replicates using $B_{\mathrm{null}} = 199$ moment-matched acyclic-null draws per trial at fixed $\alpha = 0.05$, cross-checked against empirical 0\% curl oracle $q_{95}$ thresholds. True conductances follow $g_{\mathrm{true}}\sim\mathrm{LogNormal}(0,1.2^2)$, and positive controls inject curl across 58 active triangles. Suite~A (100 Monte Carlo trials per cell, 0\%--30\% curl) combines heteroscedastic noise $\sigma_e \propto g_{\mathrm{true}}^{0.45}$ with exact, lognormal mismatched $g_{\mathrm{true}} e^{\mathcal{N}(0,1.2^2)}$, and power-compressed $g_{\mathrm{true}}^{0.25}$ proxies. Suite~B (200 Monte Carlo trials per cell, 0\%, 5\%, 10\%, and 20\% curl) evaluates gradient noise correlated across edges sharing a residue at $\rho_{\mathrm{node}}\in\{0.00, 0.35, 0.65\}$.
  \item \textbf{Atomistic Molecular Dynamics Cohorts:} We analyze 36 monomeric proteins deduplicated by PDB and UniProt identifiers from ATLAS, each simulated in explicit solvent for $3\times 100\text{ ns}$ at 300~K with CHARMM36m\cite{vandermeersche2024atlas}. Trajectories are sampled at a $100\text{ ps}$ stride and evaluated across lags $\tau \in \{100, 500, 2000\}\text{ ps}$. We also evaluate 16 CATH domains from mdCATH simulated for $5\times \sim 442\text{ ns}$ at 320~K with CHARMM22*, sampled at a $1\text{ ns}$ stride and lag $\tau = 1\text{ ns}$ across cumulative horizons $T\in\{50, 100, 250, \sim 442\}\text{ ns}$ evaluated on a fixed full-trajectory active subcomplex $\mathcal{K}_{\mathrm{act}}$\cite{mirarchi2024mdcath}. Four coordinate channels are extracted per trajectory: Cartesian side-chain centroid Gaussian TE (C$\alpha$-superposed heavy-atom centroids; virtual C$\beta$ for glycine), staggered $\chi_1$ rotamers, four-basin Ramachandran $(\phi,\psi)$ states, and three-state local contact packing\cite{mcclendon2009mutinf,ali2024contact}. Contact packing discretizes each residue's smooth $7.5\text{ \AA}$ Fermi neighbor count into coordination tertiles. For Cartesian centroids, empirical midpoint conductance magnitudes $|g_{\mathrm{MD}}^{\mathrm{mid}}| = |h_{ij}'(\bar{\psi}_{ij})|$ are evaluated from replicate-averaged equal-time ($r_{\mathrm{MD}}$) and time-symmetrized lagged ($s_{\mathrm{MD}}^{\mathrm{sym}}$) correlations, with collapse ratios computed on the covariance-symmetrized replicate-mean flow. For discrete channels, deconfounding contrasts unfiltered evaluation across all contact edges---where residues lacking a coordinate (such as Gly/Ala for $\chi_1$ or chain termini for $(\phi,\psi)$) contribute zero incident flow---against screening to chemically valid residues possessing that coordinate, followed by active-subcomplex restriction ($\mathcal{K}_{\mathrm{act}}$, $p_{\min}=0.01$) and pooled or leave-pair-out cross-fitted symmetric mutual information (MI) and total transfer entropy ($T_{i\to j}+T_{j\to i}$) flux-space $L^2$ projection. Cohort inference uses paired cluster bootstrap 95\% confidence intervals over proteins with $B = 4{,}999$ resamples, yielding exact two-sided minimum $p = 2/(B+1) = 0.0004$ (one-sided $0.0002$).
\end{enumerate}

\section{Results and Discussion}

\subsection{Detailed-Balance Coboundary Collapse and the Broadcaster--Receiver Blind Spot}

\begin{figure}[htbp]
  \centering
  \includegraphics[width=\textwidth]{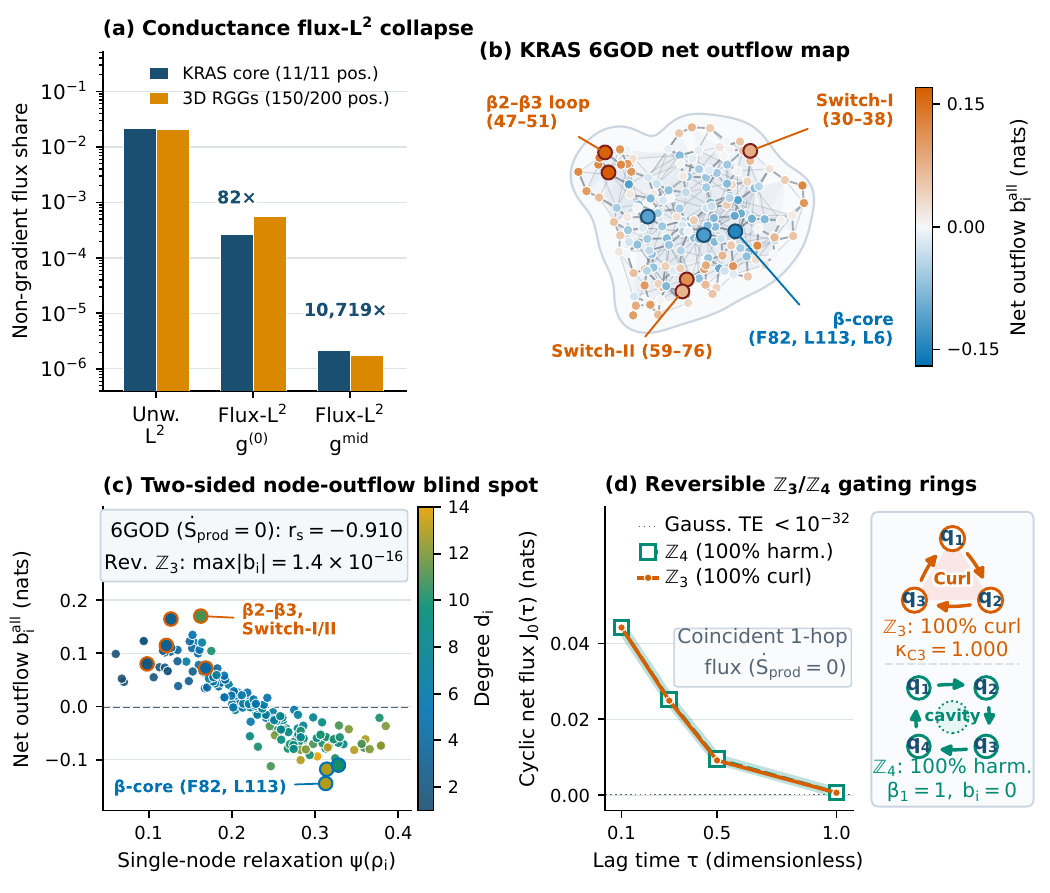}
  \caption{Equilibrium transfer-entropy dichotomy and the broadcaster--receiver blind spot. (a) Mean non-gradient flux share across the 11 singly connected KRAS catalytic cores (residues 1--166, all $g^{\mathrm{sec}} > 0$) and median share across three-dimensional random geometric graphs (RGGs; $g^{\mathrm{mid}}$ evaluated on the 150/200 all-positive-conductance subset) under unweighted $L^2$ Hodge, static $g^{(0)}$, and midpoint $g^{\mathrm{mid}}$ flux-space $L^2$ projection, showing $82\times$ to $10{,}719\times$ collapse on KRAS cores. (b) Wild-type KRAS \texttt{6GOD} catalytic core colored by equilibrium dGNM net outflow $b_i^{\mathrm{all}}$, contrasting solvent-exposed Switch-I (residues 30--38), Switch-II (59--76), and $\beta_2\text{--}\beta_3$ loop (47--51) apparent broadcasters against buried central $\beta$-sheet core receivers (F82, L113, L6). (c) Two-sided blind spot of node-level net-TE rankings: equilibrium \texttt{6GOD} dGNM ($\dot{S}_{\mathrm{prod}} = 0$) generates strong apparent broadcaster/receiver rankings governed by single-node relaxation $\psi(\rho_i)$ ($r_s = -0.910$), whereas Theorem~\ref{thm:gating_rings}'s reversible $\mathbb{Z}_3$ rotamer gating ring sustains 100\% pure curl with vanishing node outflow ($\max|b_i| = 1.4\times 10^{-16}$). (d) Exact master-equation lag sweep ($\exp(Q\tau)$ across $\tau \in \{0.1, 0.3, 0.5, 1.0\}$) and simplicial motifs for reversible 3-state rotamer $\mathbb{Z}_3$ (100\% curl) and $\mathbb{Z}_4$ (100\% cavity harmonic) gating rings, which share a coincident one-hop gating flux envelope while linear Gaussian TE vanishes ($\le 2.0\times 10^{-33}$).}
  \label{fig1_dichotomy}
\end{figure}

Theorem~\ref{thm:dgnm_collapse} predicts that gradient dominance in equilibrium dGNM transfer entropy is an algebraic consequence of symmetric harmonic detailed balance rather than an evolved signaling hierarchy. Table~\ref{tab:dichotomy} and Figure~\ref{fig1_dichotomy} confirm this prediction quantitatively across biological structures, nonbiological random geometric graphs, and exact reversible gating motifs.

\begin{table}[htbp]
\centering
\caption{Equilibrium Transfer Entropy Dichotomy Across Harmonic Gaussian Networks, Random Geometric Graphs, and Reversible Barrier-Gated Rings}
\label{tab:dichotomy}
{\fontsize{7.9}{9.8}\selectfont
\setlength{\tabcolsep}{3.3pt}
\begin{tabular}{lcccccc}
\toprule
 & & & \multicolumn{2}{c}{Residual Collapse} & & \\
\cmidrule(lr){4-5}
Harmonic Network & DAGs (all $g^{\mathrm{sec}}>0$) & Unw.\ Grad. & Static $g^{(0)}$ & Mid.\ $g^{\mathrm{mid}}$ & $r_s(\phi,\psi)$ & $\kappa_{\mathrm{C3}}$ \\
\midrule
KRAS 11 PDBs (1--166) & 11/11 (11/11) & 97.87\% & 82.0$\times$ & 10,719$\times$ & 0.9917 & 0.000 \\
KRAS 11 PDBs (full chain) & 11/11 (10/11)$^{a}$ & 98.01\% & 79.7$\times$ & 9,653$\times$ & 0.9918 & 0.000 \\
KRAS-match.\ RGGs ($N=100$) & 93/100 (75/100)$^{b}$ & 97.90\% & 32.9$\times$ & 9,503$\times$ & 0.9719 & $7.8 \times 10^{-5}$\textsuperscript{\textit{b}} \\
All 3D RGGs ($N=200$) & 187/200 (150/200)$^{b}$ & 97.78\% & 40.4$\times$ & 13,347$\times$ & 0.9724 & $8.9 \times 10^{-5}$\textsuperscript{\textit{b}} \\
WT KRAS 6GOD (1--166) & DAG (all pos.) & 98.08\% & 66.8$\times$ & 11,280$\times$ & 0.9927$^{c}$ & 0.000 \\
\midrule
\textit{Reversible Gated Ring} & \textit{Motif} & \textit{Grad.\ Share} & \textit{Curl Share} & \textit{Harm.\ Share} & \textit{Max $|b_i|$} & \textit{$\kappa_{\mathrm{C3}}$} \\
\cmidrule(lr){1-7}
Rev. $\mathbb{Z}_3$ ring (sym.) & 3-clique & $3.9 \times 10^{-29}$ & 100.0\% & 0.0\% & $1.4 \times 10^{-16}$\textsuperscript{\textit{d}} & 1.000 \\
Rev. $\mathbb{Z}_3$ ring (het.) & 3-clique & 51.2\% & 48.8\% & 0.0\% & 0.0267$^{d}$ & 1.000 \\
Rev. $\mathbb{Z}_4$ ring (sym.) & Chordless & $3.8 \times 10^{-30}$ & 0.0\% & 100.0\% & $1.0 \times 10^{-16}$\textsuperscript{\textit{d,e}} & ---$^{f}$ \\
\bottomrule
\end{tabular}}
\vspace{3pt}
\parbox{\textwidth}{\fontsize{7.9}{9.6}\selectfont \textit{Notes:} All systems obey strict microscopic detailed balance ($\dot{S}_{\mathrm{prod}} = 0$). All 11 singly connected KRAS 1--166 cores have zero negative secant edges ($0/6,529$; 6GOD exact secant flux-$L^2$ residual $4.01 \times 10^{-30}$). $^{a}$Full-chain \texttt{6GOF} (residues 1--172) splits into two disconnected components at the C terminus, yielding one zero-flow floating-point edge ($-3.7\times 10^{-16}$). $^{b}$3D RGGs ($N=200$, $124,658$ edges) have only $68$ negative signed secant edges ($0.055\%$); $\kappa_{\mathrm{C3}} = 0$ on all $187/200$ ($93/100$ KRAS-matched) strict DAGs, with all-graph mean $8.9 \times 10^{-5}$ ($7.8 \times 10^{-5}$ KRAS-matched). Midpoint $g^{\mathrm{mid}}$ collapse reports medians on the positive-conductance subset ($150/200$ graphs: $4,844\times$ cochain, $13,347\times$ flux-$L^2$, exact secant residual $\le 2.6\times 10^{-27}$). A 6-node Kirchhoff directed 3-cycle counterexample is verified in Table~S1. $^{c}$6GOD Spearman $r_s(\phi^{\mathrm{dGNM}}, \psi) = +0.9927$, whereas node outflows invert $\psi$: $r_s(b^{\mathrm{all}}, \psi) = -0.9101$ and $r_s(b^{\mathrm{contact}}, \psi) = -0.7537$. $^{d}$Max $|b_i|$ (nats). $^{e}$On the $\mathbb{Z}_4$ ring, max linear Gaussian TE is $3.0 \times 10^{-34}$ nats at $\tau = 0.5$ ($\le 2.0\times 10^{-33}$ across $\tau\in\{0.1,0.3,0.5,1.0\}$). $^{f}$Chordless $\mathbb{Z}_4$ ring has zero 3-cliques ($\beta_1 = 1$, $\eta_{\mathrm{pos\text{-}cob}} = 0.250$).}
\end{table}

Across the eleven full-chain KRAS structures, unweighted Hodge decomposition places a mean of 98.01\% of dGNM net TE flux in the gradient subspace, matching prior reports\cite{hacisuleyman2026hodge}. Yet degree-matched random geometric graphs yield a closely aligned mean gradient share of 97.90\%, with a mean difference of $+0.10$ percentage points (95\% CI $[-0.14, +0.34]$ percentage points, Table~\ref{tab:dichotomy}) and every random graph satisfying the upper bound of Theorem~\ref{thm:dgnm_collapse}. Evaluating signed secant conductances delineates the conditional positive-conductance domain quantitatively. All eleven singly connected KRAS catalytic cores satisfy $g_{ij}^{\mathrm{sec}}(\tau) > 0$ on every contact edge and form strict DAGs (full-chain C-terminal truncation notes in Table~\ref{tab:dichotomy}, note~$a$). Across the 200 three-dimensional random geometric graphs, 93.5\% form strict DAGs with fewer than 0.06\% negative secant edges (Table~\ref{tab:dichotomy}), and the reference crystal structures of ATLAS ($34/36$ DAGs) and mdCATH ($15/16$ DAGs) likewise exhibit fewer than 0.1\% negative secant edges. On the positive-conductance domain, exact secant flux projection vanishes to machine precision, and midpoint flux-$L^2$ projection collapses the residual by more than four orders of magnitude on both KRAS cores and positive-conductance random graphs (Figure~\ref{fig1_dichotomy}a and Table~\ref{tab:dichotomy}). Residual unweighted curl and harmonic terms in globular dGNMs thus reflect conductance dispersion rather than cyclic signaling, while the six-node Kirchhoff counterexample in Table~S1 confirms that strict DAG collapse requires checking secant positivity rather than assuming it from detailed balance alone.

This dichotomy exposes a bidirectional blind spot in residue broadcaster and receiver rankings adopted by directional TE workflows such as \texttt{TEntroPy}\cite{yovanno2026tentropy}. On the equilibrium wild-type KRAS catalytic core at zero entropy production, both the global net outflow $b^{\mathrm{all}}$ and the contact divergence $b^{\mathrm{contact}} = -G^\top f$ generate strong apparent signaling hierarchies. Table~\ref{tab:dichotomy} and Figure~\ref{fig1_dichotomy}b,c show that both rankings simply invert static coordination and local relaxation rates: on wild-type \texttt{6GOD}, flexible solvent-exposed regions including Switch-I (residues 30--38), Switch-II (59--76), and the $\beta_2\text{--}\beta_3$ loop (47--51) emerge as top apparent broadcasters ($b_i^{\mathrm{all}} > 0$), whereas buried central $\beta$-sheet core sites (F82, L113, L6) form the deepest receivers ($b_i^{\mathrm{all}} < 0$). Meanwhile, midpoint conductance projection collapses the residual flow by more than four orders of magnitude while Condorcet vorticity vanishes. Conversely, the symmetric reversible $\mathbb{Z}_3$ rotamer gating ring of Theorem~\ref{thm:gating_rings} operates at strict detailed balance with vanishing Gaussian transfer entropy. Its net outflow vanishes to machine precision at every residue, leaving genuine cyclic gating invisible to node outflow rankings while Hodge decomposition recovers pure curl and unit vorticity. A reversible $\mathbb{Z}_3$ control ring with heterogeneous transition rates retains unit Condorcet vorticity alongside nonzero local divergence, showing that cyclic gating does not require uniform ring symmetry. Extending the reversible motif to a chordless $\mathbb{Z}_4$ ring produces pure cavity harmonic circulation across lags $\tau \in \{0.1, 0.3, 0.5, 1.0\}$, as illustrated in Figure~\ref{fig1_dichotomy}d and Table~\ref{tab:dichotomy}. Exact boundary verifications on vertex-transitive graphs and acyclic trees appear in the Supporting Information.

\subsection{Static Coboundary Confounding in Experimental Allosteric Energetics}

\begin{figure}[htbp]
  \centering
  \includegraphics[width=\textwidth]{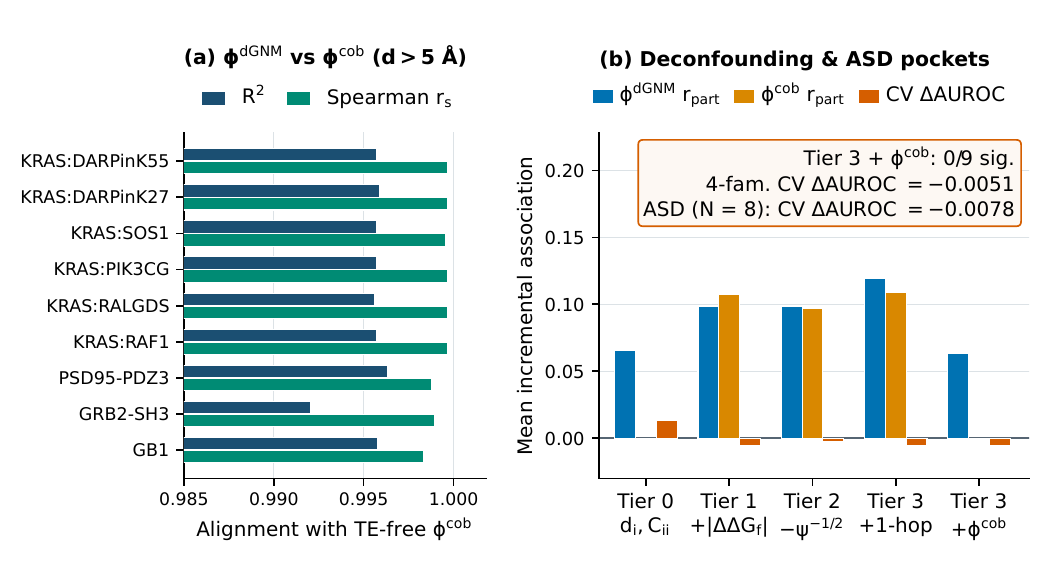}
  \caption{Static coboundary confounding of equilibrium dGNM Hodge potentials against distal experimental $|\Delta\Delta G_b|$ landscapes ($d_{\mathrm{partner}} > 5.0\text{ \AA}$) and deduplicated ASD pockets. (a) Alignment between $\phi^{\mathrm{dGNM}}$ and the TE-free structure-derived coboundary Poisson potential $\phi^{\mathrm{cob}} = (G^\top G)^+ G^\top D_{g^{(0)}} G\psi$ across all nine experimental protein--partner datasets ($R^2 = 0.9921\text{--}0.9963$, $\mathrm{Spearman}\ r_s = 0.9983\text{--}0.9997$). (b) Four-family mean partial Spearman correlation ($r_{\mathrm{part}}$) and 5-fold sequence-block cross-validated $\Delta\mathrm{AUROC}$ along the progressive conditioning ladder, showing that TE-free $\phi^{\mathrm{cob}}$ quantitatively reproduces the Tier~3 partial correlation and conditioning on $\phi^{\mathrm{cob}}$ leaves 0/9 datasets significant (4-family CV $\Delta\mathrm{AUROC} = -0.0051$; deduplicated $N=8$ ASD pockets CV $\Delta\mathrm{AUROC} = -0.0078$).}
  \label{fig2_energetics}
\end{figure}

Because $\phi^{\mathrm{dGNM}}$ satisfies the TE-free structure-derived Poisson equation $(G^\top G)\phi^{\mathrm{dGNM}} \approx G^\top D_{g^{(0)}} G\psi$, we asked whether equilibrium dGNM potentials predict distal allosteric energetics beyond static contact geometry. Figure~\ref{fig2_energetics} and Table~\ref{tab:energetics} summarize our progressive conditioning analysis across nine distal $|\Delta\Delta G_b|$ datasets from four protein families\cite{faure2022doubledeepms,weng2024kras} and eight deduplicated ASD proteins.

\begin{table}[htbp]
\centering
\caption{Progressive Conditioning Analysis of Equilibrium dGNM Hodge Potential ($\phi^{\mathrm{dGNM}}$) Against Distal Experimental $|\Delta\Delta G_b|$ Landscapes and ASD Pockets}
\label{tab:energetics}
{\fontsize{8.5}{10.5}\selectfont
\setlength{\tabcolsep}{4.0pt}
\begin{tabular}{lccccc}
\toprule
Conditioning Tier & 4-Fam.\ Mean (Med.) & 9-Pair Mean & CV $\Delta$AUROC & 4-Fam.\ $\phi^{\mathrm{cob}}$ & Sig./9 \\
\midrule
Tier 0: Degree $d_i$ + $C_{ii}(0)$ & $+$0.0654 ($+$0.0336) & $+$0.1735 & $+$0.0133 & --- & 4/9 \\
Tier 1: Tier 0 + $|\Delta\Delta G_f|$ & $+$0.0987 ($+$0.1051) & $+$0.1836 & $-$0.0051 & $+$0.1075 & 3/9 \\
Tier 2: Tier 1 + $-\psi(\rho_i)^{-1/2}$ & $+$0.0986 ($+$0.0631) & $+$0.1802 & $-$0.0028 & $+$0.0968 & 5/9 \\
Tier 3: Tier 2 + 1-hop burial & $+$0.1194 ($+$0.1384) & $+$0.1778 & $-$0.0054 & $+$0.1091 & 3/9 \\
Tier 3 + TE-free $\phi^{\mathrm{cob}}$ & $+$0.0636 ($+$0.0316) & $+$0.0248 & $-$0.0051 & --- & 0/9 \\
\midrule
\textit{Pocket Benchmark$^{a}$} & \textit{$\phi^{\mathrm{dGNM}}$ AUROC} & \textit{$-\psi^{-1/2}$ AUROC} & \textit{CV $\Delta$AUROC} & \textit{Rank-Resid.\ AUROC} & \textit{$p$-val.} \\
\cmidrule(lr){1-6}
ASD pockets ($N=8$ proteins) & 0.6755 & 0.6762 & $-$0.0078 & 0.5235 & 0.547 \\
\bottomrule
\end{tabular}}
\vspace{3pt}
\parbox{\textwidth}{\fontsize{8}{9.8}\selectfont \textit{Notes:} Upper panel reports partial Spearman correlations ($r_{\mathrm{part}}$) against distal experimental $|\Delta\Delta G_b|$ ($d_{\mathrm{partner}} > 5.0\text{ \AA}$) across 4 protein families (9 protein--partner datasets: KRAS across 6 partners from Weng et al.; PSD95-PDZ3, GRB2-SH3, and GB1 from Faure et al.); 4-Fam.\ Mean (Med.) weights the four protein families equally (averaging the six KRAS partner datasets into a single KRAS family score, matched by 4-Fam.\ $\phi^{\mathrm{cob}}$), whereas 9-Pair Mean averages across all nine datasets (six from KRAS). Tier~3 adds one-hop neighbor mean degree and mean $-\psi(\rho_i)^{-1/2}$ to Tier~2; CV $\Delta$AUROC evaluates five-fold sequence-block logistic classification of top-20\% distal $|\Delta\Delta G_b|$ hotspots. Across all 9 datasets, $\phi^{\mathrm{dGNM}}$ aligns with the TE-free structure-derived coboundary Poisson potential $\phi^{\mathrm{cob}} = (G^\top G)^+ G^\top D_{g^{(0)}} G\psi$ to $R^2 = 0.9921\text{--}0.9963$ ($r_s = 0.9983\text{--}0.9997$). Significance counts use two-sided sequence-block bootstrap $p < 0.05$ ($B = 2{,}000$). $^{a}$Eight PDB- and UniProt-deduplicated ATLAS proteins with verified non-overlapping ASD allosteric pockets (static baseline conditioning on degree, $C_{ii}(0)$, $-\psi(\rho_i)^{-1/2}$, C$\alpha$ RMSF, and one-hop mean degree; CV AUROC $= 0.6529$; rank-residual AUROC $= 0.5235$, two-sided $B = 4{,}999$ bootstrap $p = 0.547$).}
\end{table}

Across all nine distal binding landscapes, $\phi^{\mathrm{dGNM}}$ aligns nearly identically with the TE-free structure-derived coboundary potential $\phi^{\mathrm{cob}}$, exceeding $R^2 = 0.992$ in Figure~\ref{fig2_energetics}a. Progressively conditioning on contact degree, equal-time fluctuation amplitude, experimental folding stability $|\Delta\Delta G_f|$, warped relaxation potential $-\psi(\rho_i)^{-1/2}$, and one-hop neighborhood burial (Tiers~0--3) leaves a modest apparent partial correlation. However, the TE-free baseline $\phi^{\mathrm{cob}}$ quantitatively reproduces that same partial correlation across all four protein families, as shown in Table~\ref{tab:energetics}. Conditioning further on $\phi^{\mathrm{cob}}$ eliminates statistical significance in all nine datasets and yields a slightly negative change in AUROC under cross validation across sequence blocks. The same collapse holds across the eight deduplicated ASD pocket proteins in Figure~\ref{fig2_energetics}b and Table~\ref{tab:energetics}, where $-\psi(\rho_i)^{-1/2}$ matches the raw discrimination of $\phi^{\mathrm{dGNM}}$ and adding $\phi^{\mathrm{dGNM}}$ provides no cross-validated gain. Equilibrium dGNM potentials therefore act as a conductance-weighted smoother of static residue burial rather than a measure of dynamic allosteric transmission.

\subsection{Noise Calibration, Proxy Misspecification, and Detector Divergence}

\begin{figure}[htbp]
  \centering
  \includegraphics[width=\textwidth]{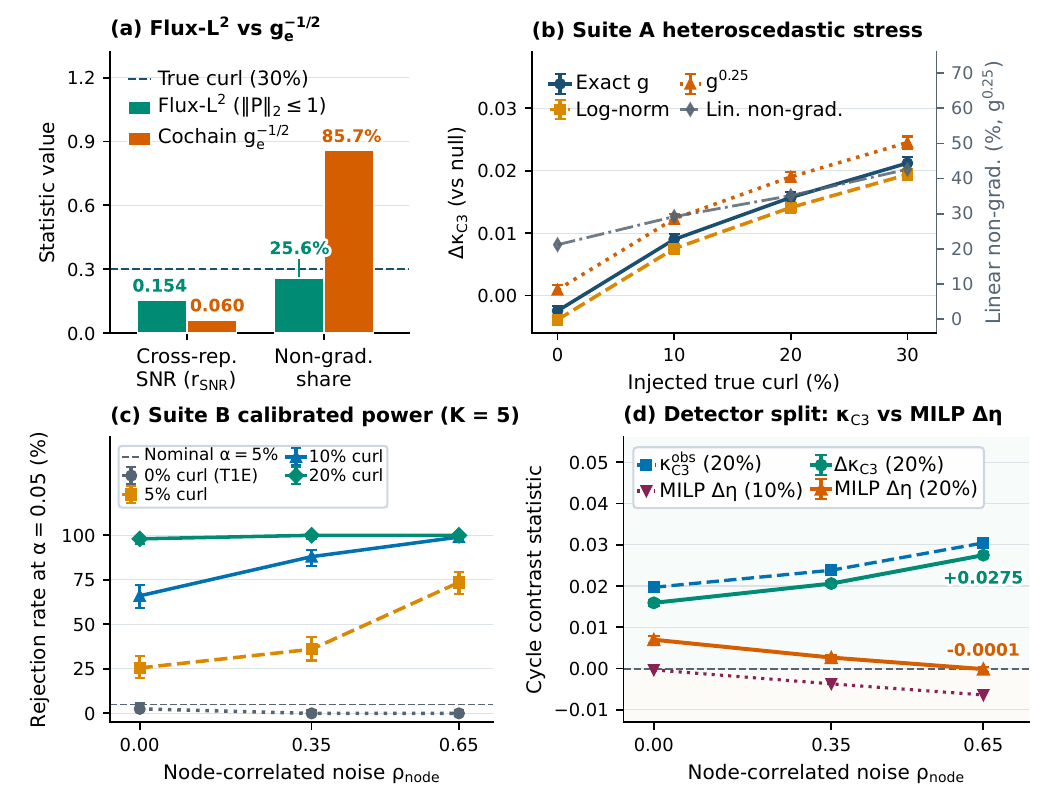}
  \caption{Calibrated fixed-$\alpha$ ($\alpha = 0.05$, $B_{\mathrm{null}} = 199$) stress benchmarks on KRAS 6GOD ($K=5$, $\mathrm{SNR}=15\%$). (a) At 30\% injected true curl, unit-norm flux-space $L^2$ decomposition preserves cross-replicate SNR identically ($r_{\mathrm{SNR}} = 0.154$) and recovers 25.6\% non-gradient flux, whereas inverse-conductance cochain rescaling ($1/\sqrt{g_e}$) degrades SNR $2.5\times$ to $0.060$ and inflates the residual share to 85.7\%. (b) Suite~A heteroscedastic noise ($\sigma_e \propto g_{\mathrm{true}}^{0.45}$, 100 Monte Carlo trials) across exact, log-normal mismatched, and $g^{0.25}$-compressed proxies: linear non-gradient share rises to $+21.2\%$ at 0\% curl (right axis, gray dash-dot), whereas $\Delta\kappa_{\mathrm{C3}}$ remains calibrated at 0\% curl and scales cleanly across 10\%--30\% curl. (c) Suite~B calibrated rejection rate at $\alpha = 0.05$ (200 trials) vs node-correlated gradient noise $\rho_{\mathrm{node}}$: 0\% curl Type~I error stays controlled ($\le 2.5\%$) while statistical power rises monotonically with $\rho_{\mathrm{node}}$ at 5\%, 10\%, and 20\% curl. (d) Suite~B detector split: $\kappa_{\mathrm{C3}}^{\mathrm{obs}}$ and $\Delta\kappa_{\mathrm{C3}}$ rise monotonically with $\rho_{\mathrm{node}}$, whereas exact HiGHS MILP $\Delta\eta_{\mathrm{pos\text{-}cob}}$ turns negative toward conservatism ($-0.0001$ at 20\% curl and $-0.0064$ at 10\% curl for $\rho_{\mathrm{node}} = 0.65$).}
  \label{fig3_calibration}
\end{figure}

Before analyzing atomistic trajectories, we calibrated our estimators on the wild-type KRAS catalytic core at an empirical signal to noise ratio of 15\%. Figure~\ref{fig3_calibration} and Table~\ref{tab:calibration} report the five-replicate stress benchmarks, while Table~S3 provides the three-replicate and homoscedastic grids.

\begin{table}[htbp]
\centering
\caption{Calibrated Fixed-$\alpha$ ($\alpha = 0.05$, $B_{\mathrm{null}} = 199$) Type~I Error, Statistical Power, and Exact MILP Feedback-Arc Benchmarks on KRAS 6GOD ($K=5$, $\mathrm{SNR}=15\%$)}
\label{tab:calibration}
{\fontsize{8.0}{9.8}\selectfont
\setlength{\tabcolsep}{3.5pt}
\begin{tabular}{lccccc}
\toprule
\multicolumn{6}{l}{\textbf{Panel A: Heteroscedastic Noise ($\sigma_e \propto g_{\mathrm{true}}^{0.45}$) + Proxy Misspecification (100 Monte Carlo Trials)}} \\
\textit{Regime ($K=5$)} & \textit{Lin.\ Non-Grad.} & \textit{$\Delta\kappa_{\mathrm{C3}}$ [95\% CI]} & \textit{Rej.\ ($\alpha=0.05$)} & \textit{Oracle $q_{95}$} & \textit{MILP $\Delta\eta_{\mathrm{pos\text{-}cob}}$} \\
\cmidrule(lr){1-6}
0\% curl, Exact $g$ & $-$0.1\% & $-$0.0024 [$-$0.0031, $-$0.0017] & 0.0\% & 5.0\% & $-$0.0067 \\
0\% curl, Log-norm & $+$18.8\% & $-$0.0039 [$-$0.0045, $-$0.0032] & 0.0\% & 5.0\% & $-$0.0105 \\
0\% curl, $g^{0.25}$ & $+$21.2\% & $+$0.0009 [$+$0.0002, $+$0.0017] & 6.0\% & 5.0\% & $-$0.0010 \\
10\% curl, Exact $g$ & $+$10.6\% & $+$0.0090 [$+$0.0082, $+$0.0098] & 70.0\% & 73.0\% & $+$0.0002 \\
10\% curl, Log-norm & $+$26.3\% & $+$0.0075 [$+$0.0067, $+$0.0083] & 54.0\% & 68.0\% & $-$0.0029 \\
10\% curl, $g^{0.25}$ & $+$29.2\% & $+$0.0123 [$+$0.0115, $+$0.0131] & 93.0\% & 67.0\% & $+$0.0061 \\
20\% curl, Exact $g$ & $+$19.5\% & $+$0.0157 [$+$0.0149, $+$0.0165] & 97.0\% & 94.0\% & $+$0.0065 \\
20\% curl, Log-norm & $+$32.6\% & $+$0.0141 [$+$0.0133, $+$0.0149] & 92.0\% & 96.0\% & $+$0.0029 \\
20\% curl, $g^{0.25}$ & $+$35.1\% & $+$0.0190 [$+$0.0182, $+$0.0198] & 100.0\% & 94.0\% & $+$0.0125 \\
\midrule
\multicolumn{6}{l}{\textbf{Panel B: Node-Correlated Gradient Noise ($\rho_{\mathrm{node}} \in \{0.00, 0.35, 0.65\}$, 200 Monte Carlo Trials)}} \\
\textit{Regime ($K=5$)} & \textit{$\kappa_{\mathrm{C3}}^{\mathrm{obs}}$} & \textit{$\Delta\kappa_{\mathrm{C3}}$ [95\% CI]} & \textit{Rej.\ ($\alpha=0.05$)} & \textit{Oracle $q_{95}$} & \textit{MILP $\Delta\eta_{\mathrm{pos\text{-}cob}}$} \\
\cmidrule(lr){1-6}
0\% curl, $\rho_{\mathrm{node}}=0.00$ & $+$0.0016 & $-$0.0021 [$-$0.0026, $-$0.0015] & 2.5\% & 5.0\% & $-$0.0077 \\
0\% curl, $\rho_{\mathrm{node}}=0.35$ & $+$0.0017 & $-$0.0014 [$-$0.0019, $-$0.0009] & 0.0\% & 5.0\% & $-$0.0100 \\
0\% curl, $\rho_{\mathrm{node}}=0.65$ & $+$0.0010 & $-$0.0019 [$-$0.0023, $-$0.0015] & 0.0\% & 5.0\% & $-$0.0123 \\
5\% curl, $\rho_{\mathrm{node}}=0.00$ & $+$0.0076 & $+$0.0039 [$+$0.0033, $+$0.0045] & 25.5\% & 22.0\% & $-$0.0034 \\
5\% curl, $\rho_{\mathrm{node}}=0.35$ & $+$0.0092 & $+$0.0060 [$+$0.0054, $+$0.0065] & 36.0\% & 40.5\% & $-$0.0067 \\
5\% curl, $\rho_{\mathrm{node}}=0.65$ & $+$0.0122 & $+$0.0093 [$+$0.0089, $+$0.0098] & 73.5\% & 80.5\% & $-$0.0105 \\
10\% curl, $\rho_{\mathrm{node}}=0.00$ & $+$0.0127 & $+$0.0089 [$+$0.0083, $+$0.0095] & 66.0\% & 57.0\% & $-$0.0003 \\
10\% curl, $\rho_{\mathrm{node}}=0.35$ & $+$0.0148 & $+$0.0116 [$+$0.0111, $+$0.0121] & 88.0\% & 72.5\% & $-$0.0037 \\
10\% curl, $\rho_{\mathrm{node}}=0.65$ & $+$0.0196 & $+$0.0167 [$+$0.0161, $+$0.0172] & 99.0\% & 98.0\% & $-$0.0064 \\
20\% curl, $\rho_{\mathrm{node}}=0.00$ & $+$0.0197 & $+$0.0159 [$+$0.0153, $+$0.0165] & 98.0\% & 90.0\% & $+$0.0070 \\
20\% curl, $\rho_{\mathrm{node}}=0.35$ & $+$0.0238 & $+$0.0206 [$+$0.0199, $+$0.0212] & 100.0\% & 99.0\% & $+$0.0027 \\
20\% curl, $\rho_{\mathrm{node}}=0.65$ & $+$0.0304 & $+$0.0275 [$+$0.0268, $+$0.0281] & 100.0\% & 100.0\% & $-$0.0001 \\
\bottomrule
\end{tabular}}
\vspace{3pt}
\parbox{\textwidth}{\fontsize{7.8}{9.5}\selectfont \textit{Notes:} Formal per-trial hypothesis testing uses $B_{\mathrm{null}} = 199$ independent moment-matched acyclic-null draws ($p_{\mathrm{null}} \le 0.05$); $\Delta\kappa_{\mathrm{C3}}$ subtracts the 199-draw acyclic-null mean, and Oracle $q_{95}$ reports empirical power using the empirical 0\% curl 95th-percentile threshold of paired single-draw $\Delta\kappa_{\mathrm{C3}}$. All cells satisfy exact SNR conservation ($\max|\mathrm{err}| = 0.0$) and Empirical Bayes moderation mean $\lambda_{\mathrm{EB}} = 0.554$. In Panel~A at 0\% curl, exact and log-normal proxies show zero Type~I error inflation ($0.0\%$), whereas extreme $g^{0.25}$ compression adds a minor $+0.0009$ acyclic-null offset ($6.0\%$ rejection, alongside a $+21.2\%$ linear projection residual). In Panel~B, Type~I error at 0\% curl remains controlled ($0.0\%\text{--}2.5\%$), calibrated $\kappa_{\mathrm{C3}}$ power increases monotonically with $\rho_{\mathrm{node}}$ at every nonzero curl level, and HiGHS MILP $\Delta\eta_{\mathrm{pos\text{-}cob}}$ (globally optimal within solver tolerance $\le 10^{-9}$) shifts negatively toward conservatism as $\rho_{\mathrm{node}}$ increases. Full $K=3$ and 30\% curl grids appear in Table~S3.}
\end{table}

Three methodological lessons emerge from these calibrated benchmarks. First, Figure~\ref{fig3_calibration}a confirms why cochain rescaling by inverse square-root conductances breaks down under estimation noise: at 30\% injected curl, dividing by $\sqrt{g_e}$ degrades replicate signal coherence more than twofold and inflates the apparent residual share to 85.7\%, whereas flux-space $L^2$ projection preserves $r_{\mathrm{SNR}}$ identically and recovers 25.6\%. Pure white-noise simulations likewise confirm that unsigned quadratic node curl energies inflate reliability to an intraclass correlation ($\mathrm{ICC} = 0.842$, Table~S1), whereas signed linear components stay unbiased near zero.

Second, Suite~A in Table~\ref{tab:calibration} and Figure~\ref{fig3_calibration}b demonstrates that misspecified proxy conductances mimic curl in linear projections while leaving calibrated cycle tests controlled. Under heteroscedastic noise at $K=5$, zero-curl lognormal mismatched and $g^{0.25}$-compressed proxies generate $+18.8\%$ and $+21.2\%$ linear residuals, yet formal $\alpha = 0.05$ Condorcet vorticity tests maintain $0.0\%$ Type~I error under exact and lognormal proxies and $6.0\%$ under extreme $g^{0.25}$ compression. Under exact and lognormal proxies at $K=5$, calibrated power rises from $70.0\%$ and $54.0\%$ at 10\% curl to $97.0\%$ and $92.0\%$ at 20\% curl, closely tracking empirical oracle $q_{95}$ power of $73.0\%$ and $68.0\%$ at 10\% curl in Table~\ref{tab:calibration}A, while three-replicate grids follow the same pattern in Table~S3. Under extreme $g^{0.25}$ compression at 10\% curl, nominal $93.0\%$ rejection exceeds $67.0\%$ oracle $q_{95}$ power partly due to a minor $+0.0009$ zero-curl acyclic-null offset alongside the $6.0\%$ Type~I error.

Third, Suite~B in Table~\ref{tab:calibration} and Figure~\ref{fig3_calibration}c--d establishes true fixed-$\alpha$ statistical power divergence under gradient noise correlated at shared residues. Such correlation arises in MD trajectories whenever thermal motion of one residue perturbs TE estimates across all of its contacting edges. Because residue-correlated noise stays inside the gradient subspace whereas independent edge noise in the acyclic null scatters energy into curl, empirical Type~I error at 0\% curl stays strictly controlled across all six regimes ($0.0\%\text{--}2.5\%$, Table~\ref{tab:calibration} and Table~S3). At every nonzero curl level, calibrated $\kappa_{\mathrm{C3}}$ statistical power increases monotonically with $\rho_{\mathrm{node}}$: for $K=5$, 5\% curl power climbs from 25.5\% to 73.5\% and 10\% curl power climbs from 66.0\% to 99.0\% (for $K=3$, 20\% curl power rises from 62.5\% to 97.5\%, Table~S3), with oracle $q_{95}$ thresholds confirming the same monotonic gain. Simultaneously, exact HiGHS MILP feedback-arc contrasts $\Delta\eta_{\mathrm{pos\text{-}cob}}$ shift progressively downward toward conservatism as $\rho_{\mathrm{node}}$ increases ($+0.0070 \to +0.0027 \to -0.0001$ at 20\% curl; $-0.0003 \to -0.0037 \to -0.0064$ at 10\% curl). This calibrated power split establishes $\kappa_{\mathrm{C3}}$, paired with raw values and 199-draw acyclic-null tests, as our primary discriminator for cyclic flow in biomolecular simulations.

\subsection{Sub-Microsecond All-Atom Molecular Dynamics: ATLAS and mdCATH Cohorts}

\begin{figure}[htbp]
  \centering
  \includegraphics[width=\textwidth]{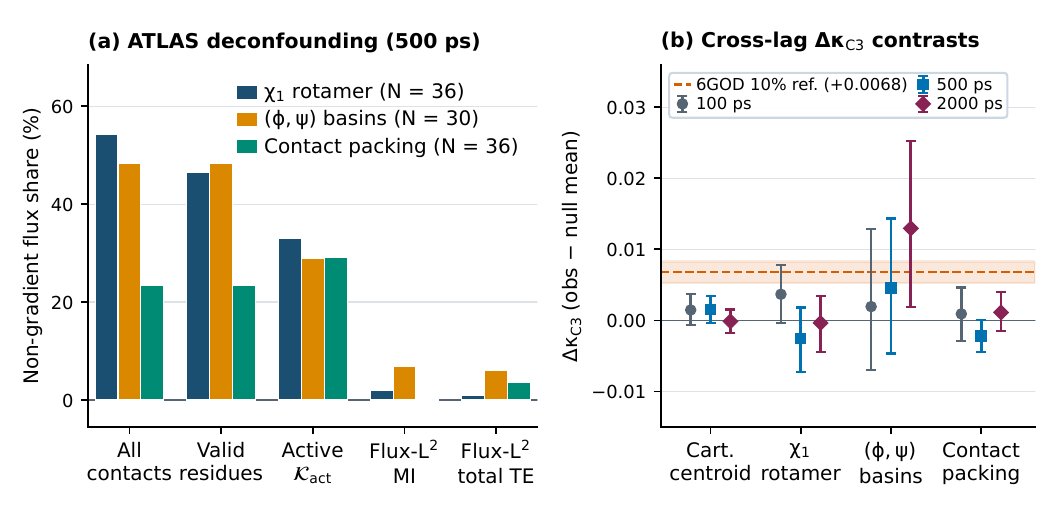}
  \caption{Deconfounding ladder and cross-lag weight-invariant cycle contrasts on deduplicated ATLAS explicit-solvent MD ($N=36$ independent proteins, $3\times 100\text{ ns}$ at 300~K). (a) Progressive reduction of the descriptive unclipped cross-replicate non-gradient ratio across all five stages at $\tau = 500\text{ ps}$, from unfiltered evaluation across all contact edges ($54.2\%$ for $\chi_1$ rotamers) through valid-residue screening and active-subcomplex ($\mathcal{K}_{\mathrm{act}}$) restriction to pooled flux-space $L^2$ conductance projection ($+1.9\%$ MI / $+0.9\%$ total TE for $\chi_1$; $-0.2\%$ / $+3.5\%$ for contact packing). (b) Cross-lag ($\tau \in \{100, 500, 2000\}\text{ ps}$) paired $\Delta\kappa_{\mathrm{C3}}$ means and 95\% protein-cluster bootstrap CIs across all four channels shown alongside the single-graph heteroscedastic reference benchmark on 6GOD ($K=3$) at 10\% injected curl ($+0.0068$ $[+0.0053, +0.0083]$, Table~S3).}
  \label{fig4_atlas}
\end{figure}

\begin{figure}[htbp]
  \centering
  \includegraphics[width=\textwidth]{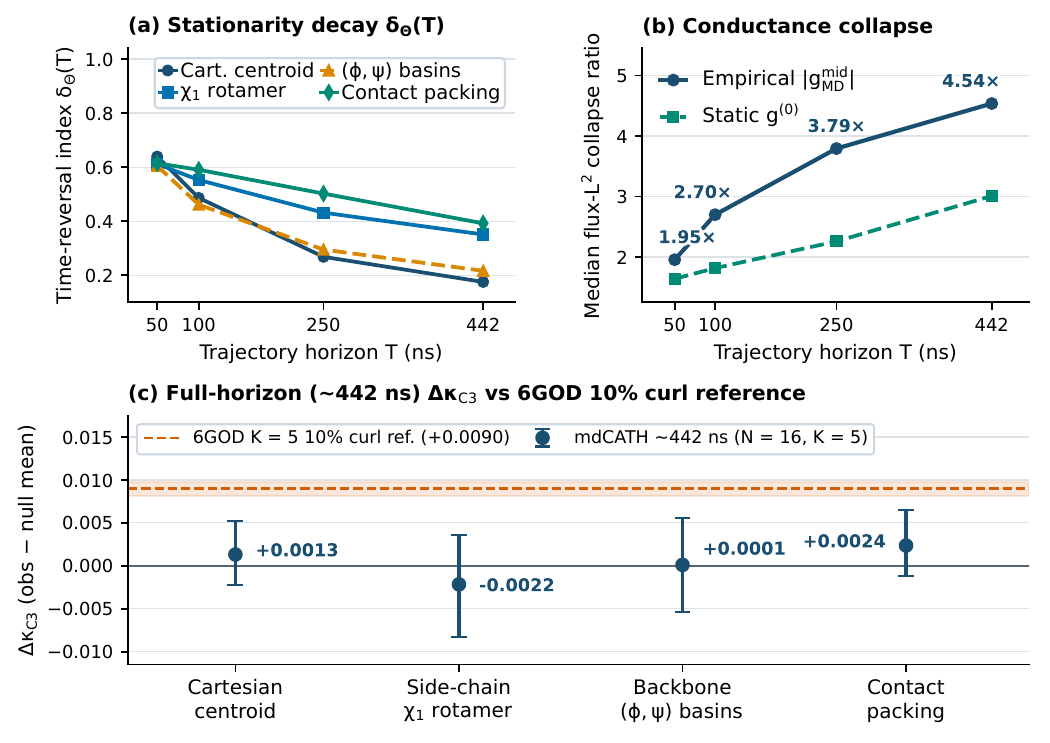}
  \caption{Sampling-horizon scaling and sub-microsecond contrasts on mdCATH ($N=16$ CATH domains, $5\times \sim 442\text{ ns}$ at 320~K, lag $\tau = 1\text{ ns}$). (a) Monotonic decay of the time-reversal non-stationarity index $\delta_\Theta(T)$ across $50\text{--}442\text{ ns}$ for all four coordinate channels, consistent with progressive relaxation of finite-window drift. (b) Monotonic strengthening of Cartesian side-chain centroid flux-space $L^2$ conductance collapse ratios ($1.64\times \to 3.01\times$ static $g^{(0)}$; $1.95\times \to 4.54\times$ empirical magnitude $|g_{\mathrm{MD}}^{\mathrm{mid}}|$) as estimation noise diminishes. (c) Full-horizon ($\sim 442\text{ ns}$) paired $\Delta\kappa_{\mathrm{C3}}$ with 95\% cluster-bootstrap CIs across all four channels shown alongside the single-graph heteroscedastic reference benchmark on 6GOD ($K=5$) at 10\% injected curl ($+0.0090$ $[+0.0082, +0.0098]$, Table~\ref{tab:calibration}A).}
  \label{fig5_mdcath}
\end{figure}

Applying the calibrated framework to our two deduplicated atomistic cohorts separates apparent torsional residuals into their geometric and statistical components, as summarized in Figures~\ref{fig4_atlas} and \ref{fig5_mdcath} and Table~\ref{tab:md_cohorts}.

\begin{table}[htbp]
\centering
\caption{Calibrated Flux-Space Decomposition, Leave-Pair-Out Cross-Fitted Conductances, and Fixed-$\alpha$ Cycle Tests Across Deduplicated ATLAS ($3\times 100\text{ ns}$) and mdCATH ($5\times \sim 442\text{ ns}$) Cohorts}
\label{tab:md_cohorts}
{\fontsize{8.0}{9.8}\selectfont
\setlength{\tabcolsep}{3.6pt}
\begin{tabular}{lcccccc}
\toprule
 & \multicolumn{3}{c}{Descriptive Linear Non-Grad.} & \multicolumn{3}{c}{Calibrated Scale-Free Cycle Tests} \\
 & \multicolumn{3}{c}{(Proxy-Sensitive)} & \multicolumn{3}{c}{($\alpha = 0.05$, Acyclic Null)} \\
\cmidrule(lr){2-4}\cmidrule(lr){5-7}
Channel ($N$) & Unw. & Pooled & Cross-fit & Rej. & $\Delta\kappa_{\mathrm{C3}}$ [95\% CI] & MILP $\Delta\eta_{\mathrm{pos\text{-}cob}}$ \\
\midrule
\multicolumn{7}{l}{\textit{ATLAS Cohort ($N=36$ Deduplicated Proteins, $3 \times 100\text{ ns}$, 300 K, Lag $\tau = 500\text{ ps}$)}} \\
Cartesian centroid (36) & 21.8\% & $+$7.1\%$^{a}$ & $+$16.4\% & 1/36 & $+$0.0015 [$-$0.0004, $+$0.0034] & $-$0.0147 \\
$\chi_1$ rotamer (36) & 33.1\% & $+$1.9\% & $+$17.5\% & 0/36 & $-$0.0026 [$-$0.0073, $+$0.0018] & $-$0.0080 \\
$(\phi,\psi)$ basins (30) & 28.9\% & $+$6.9\% & $+$23.4\% & 0/30 & $+$0.0046 [$-$0.0047, $+$0.0143] & $-$0.0098 \\
Contact packing (36) & 29.1\% & $-$0.2\% & $+$18.5\% & 1/36 & $-$0.0022 [$-$0.0044, 0.0000] & $-$0.0148 \\
\midrule
\multicolumn{7}{l}{\textit{mdCATH Cohort ($N=16$ CATH Domains, $5 \times \sim 442\text{ ns}$, 320 K, Lag $\tau = 1\text{ ns}$, Full Horizon)}} \\
Cartesian centroid (16) & 16.6\% & $+$2.8\%$^{a}$ & $+$6.7\% & 2/16 & $+$0.0013 [$-$0.0022, $+$0.0053] & $-$0.0079 \\
$\chi_1$ rotamer$^{b}$ (16) & 33.8\% & $+$13.3\% & $+$21.3\% & 1/16 & $-$0.0022 [$-$0.0083, $+$0.0036] & $+$0.0010 \\
$(\phi,\psi)$ basins$^{c}$ (15) & 40.5\% & $+$21.8\% & $+$31.7\% & 0/15 & $+$0.0001 [$-$0.0053, $+$0.0055] & $-$0.0055 \\
Contact packing (16) & 16.5\% & $+$0.6\% & $+$7.8\% & 2/16 & $+$0.0024 [$-$0.0012, $+$0.0065] & $-$0.0117 \\
\bottomrule
\end{tabular}}
\vspace{3pt}
\parbox{\textwidth}{\fontsize{7.8}{9.5}\selectfont \textit{Notes:} Discrete channels use $\mathcal{K}_{\mathrm{act}}$ ($p_{\min} = 0.01$; $|E|\ge 10, |\mathcal{T}|\ge 3$) after time-reversal symmetrization. Unw., Pooled, and Cross-fit report descriptive unclipped cross-replicate non-gradient shares under unweighted, pooled MI (static $g^{(0)}$ for Cartesian), and leave-pair-out $\hat{g}^{(-r,-r')}$ conductances (cross-fitted $\overline{C}_{\mathrm{non\text{-}grad}}$ $p \le 0.016$ across all eight pairs; pooled MI $p$ values and total-TE shares in Table~S2). Rej.\ counts per-system rejections at $\alpha = 0.05$ ($B_{\mathrm{null}} = 199$ moment-matched acyclic-null draws; all binomial $p \ge 0.189$); $\Delta\kappa_{\mathrm{C3}}$ subtracts the 199-draw acyclic-null mean and HiGHS MILP $\Delta\eta_{\mathrm{pos\text{-}cob}}$ subtracts the paired acyclic-null flow residual ($B=4{,}999$ protein-cluster bootstrap 95\% CIs, exact two-sided minimum $p = 0.0004$). $^{a}$Cartesian median flux-$L^2$ collapse ratios are $1.96\times$ ($g^{(0)}$) and $3.59\times$ ($|g_{\mathrm{MD}}^{\mathrm{mid}}|$) in ATLAS, and $3.01\times$ / $4.54\times$ in mdCATH. $^{b}$mdCATH $\chi_1$ pooled MI ($+$13.3\%; total TE $+$2.4\%) reflects \texttt{1gnlA03} ($c_{\mathrm{null}} = 1.321$, $\kappa_{\mathrm{C3}}^{\mathrm{obs}} = -0.0084$ vs acyclic-null mean $+0.0050$, $p_{\mathrm{null}} = 0.965$). $^{c}$mdCATH $(\phi,\psi)$ includes \texttt{1dk8A02} ($c_{\mathrm{null}} = 1.009$); $\Delta\kappa_{\mathrm{C3}} = +0.0001$ ($p = 0.960$, $0/15$ rejected).}
\end{table}

On the 36 ATLAS proteins at $\tau = 500\text{ ps}$, unweighted full-complex Hodge decomposition assigns 54.2\% residual flux to $\chi_1$ rotamers, 48.2\% to Ramachandran $(\phi,\psi)$ basins, and 23.3\% to contact packing. Restricting to chemically valid residues and the active subcomplex $\mathcal{K}_{\mathrm{act}}$ with path symmetrization lowers the torsional unweighted shares to 33.1\% and 28.9\% in Figure~\ref{fig4_atlas}a, and pooled MI flux-space projection reduces them further to $+1.9\%$ for $\chi_1$ and $-0.2\%$ for contact packing in Table~\ref{tab:md_cohorts}, whereas higher leave-pair-out cross-fitted shares ($+16.4\%$ to $+23.4\%$) reflect single-trajectory conductance proxy noise at $K=3$ via the Suite~A leakage mechanism and narrow once $K=5$ in mdCATH. At the primary $500\text{ ps}$ lag, per-protein calibrated $\alpha = 0.05$ rejections remain at or below 2.8\% across all four channels ($1/36$, $0/36$, $0/30$, and $1/36$; all exact binomial $p \ge 0.842$), every $\Delta\kappa_{\mathrm{C3}}$ 95\% confidence interval spans zero (Figure~\ref{fig4_atlas}b), and exact HiGHS MILP $\Delta\eta_{\mathrm{pos\text{-}cob}}$ values are negative ($-0.0080$ to $-0.0148$). Across the secondary $100\text{ ps}$ and $2000\text{ ps}$ lags (Table~S2), dense channels stay consistent with the acyclic null, with $100\text{ ps}$ contact packing retaining a null cohort mean despite $5/36$ unadjusted single-protein rejections. Sparse triangles in $2000\text{ ps}$ Ramachandran $(\phi,\psi)$ basins yield a tail-skewed mean offset, whereas $0/30$ proteins reject individually and the cohort median stays near zero (Table~S2).

The replicated mdCATH ensembles test whether coherent anharmonic curl emerges as sampling approaches half a microsecond at 320~K. As cumulative horizon $T$ grows from $50$ to $\sim 442\text{ ns}$, $\delta_\Theta(T)$ decays monotonically across every channel (Figure~\ref{fig5_mdcath}a) while Cartesian centroid conductance collapse strengthens to $3.01\times$ under sign-free static $g^{(0)}$ and $4.54\times$ under empirical magnitude $|g_{\mathrm{MD}}^{\mathrm{mid}}|$ (Figure~\ref{fig5_mdcath}b). Across all four channels in Table~\ref{tab:md_cohorts} and Figure~\ref{fig5_mdcath}c, per-domain $\alpha = 0.05$ rejections remain at $0/15$ to $2/16$ (all binomial $p \ge 0.189$), and every $\Delta\kappa_{\mathrm{C3}}$ 95\% confidence interval spans zero closely around the null ($+0.0013$ Cartesian, $-0.0022$ $\chi_1$, $+0.0001$ Ramachandran $(\phi,\psi)$, and $+0.0024$ contact packing), with all four upper confidence bounds lying below the single-graph reference benchmark on \texttt{6GOD} ($K=5$) at 10\% injected curl ($+0.0090$; nonnegative-signal subset checks in Table~S2).

Three empirical diagnostics in ATLAS and mdCATH align directly with our synthetic stress benchmarks. First, the $+13.3\%$ pooled MI share for mdCATH $\chi_1$ rotamers is pulled upward by one high-signal domain (CATH domain \texttt{1gnlA03}, Table~\ref{tab:md_cohorts}, note~$b$) whose acyclic-null vorticity contrast remains negative and whose total-TE cohort share drops to $+2.4\%$. Second, leave-pair-out cross-fitted conductances $\hat{g}^{(-r,-r')}$ rule out in-sample projector overfitting and remain consistent with the proxy-estimation leakage mechanism calibrated in Suite~A: positive linear residuals (denominator-free $\overline{C}_{\mathrm{non\text{-}grad}}$ two-sided $p \le 0.016$ across all eight cohort--channel pairs) drop from $+16.4\%$ to $+23.4\%$ in $K=3$ ATLAS to $+6.7\%$ Cartesian and $+7.8\%$ contact packing once three held-out trajectories are averaged in $K=5$ mdCATH, underscoring why weight-invariant $\kappa_{\mathrm{C3}}$ is required alongside linear projections. Third, negative MILP $\Delta\eta_{\mathrm{pos\text{-}cob}}$ values across dense channels mirror the conservative shift produced by residue-correlated gradient noise in Suite~B.

\subsection{Practical Guidelines and Sampling-Horizon Scope}

Together, our theorems, stress calibrations, and cohort evaluations establish a concise diagnostic protocol for analyzing equilibrium protein ensembles with transfer entropy and Hodge theory:
\begin{enumerate}
  \item \textbf{Audit rankings against relaxation and secant positivity:} Before interpreting broadcaster scores\cite{yovanno2026tentropy} or unweighted potentials\cite{hacisuleyman2026hodge} as directional signaling, test incremental prediction beyond contact degree, warped relaxation potential $-\psi(\rho_i)^{-1/2}$, and TE-free $\phi^{\mathrm{cob}}$, and inspect exact secant conductances rather than assuming isolated 3-cycles rule out harmonic equilibrium.
  \item \textbf{Separate geometry from cycle topology:} Restrict discrete channels to $\mathcal{K}_{\mathrm{act}}$, track equilibration via $\delta_\Theta(T)$, and project onto conductances in flux space without rescaling cochains, backing descriptive ratios with denominator-free linear covariance tests.
  \item \textbf{Pair fixed-$\alpha$ vorticity with calibrated nulls:} Because proxy mismatch and finite-replicate conductance estimation leak into linear residuals while correlated noise makes exact MILP feedback-arc contrasts conservative, report Condorcet vorticity alongside raw values and $B_{\mathrm{null}}=199$ moment-matched acyclic-null tests.
\end{enumerate}

Finally, we emphasize explicit geometric and sampling-horizon scope boundaries. Because $\kappa_{\mathrm{C3}}$ measures sign-circulation consistency on a specific contact complex rather than inverting universally to physical curl energy across distinct protein graphs, the \texttt{6GOD} 10\% curl calibration serves as a single-graph reference curve rather than a universal cross-protein physical upper bound. Across the $100\text{--}442\text{ ns}$ equilibrium windows in ATLAS and mdCATH, dense channels (Cartesian centroids, $\chi_1$ rotamers, and contact packing) show no cohort-level excess circulation over the acyclic null, while sparse-triangle Ramachandran $(\phi,\psi)$ channels carry wider uncertainty at shorter $100\text{ ns}$ windows before centering on zero at $\sim 442\text{ ns}$. These submicrosecond cohort findings neither exclude isolated single-domain heterogeneity nor extrapolate to conformational gating, cryptic pocket opening, or catalytic turnover on microsecond-to-millisecond timescales\cite{meller2023pocketminer,huang2026cas9}.

\section{Conclusions}

We have established a conditional statistical-mechanics dichotomy for pairwise transfer entropy in equilibrium biomolecular networks together with a calibrated simplicial Hodge framework for atomistic simulations. In symmetric harmonic Gaussian networks, detailed balance collapses single-lag pairwise net transfer entropy into an exact secant-conductance representation that forms an acyclic coboundary on positive-conductance globular cores and explains apparent broadcaster rankings without predictive gain over TE-free Poisson geometry, while admitting isolated negative-secant 3-cycles on general Kirchhoff graphs. Conversely, reversible anharmonic gating of kinetic barriers sustains pure simplicial curl or cavity harmonic circulation at zero entropy production while remaining invisible to residue outflow sums. By combining active subcomplex restriction, orthogonal flux-space projection, time-reversal symmetrization, moment-matched acyclic nulls, exact MILP feedback-arc optimization, and fixed-significance Condorcet vorticity testing, our framework separates apparent torsional residuals into geometric and proxy-mismatch artifacts and provides a calibrated foundation for topological information-flow analysis in computational chemistry.

\begin{suppinfo}
Line-by-line proofs of Theorems~1 and 2 (including the uniform two-sided path-expectation existence proof for Theorem~2a) and Proposition~3(i)--(iii); machine-precision boundary counterexamples including the 6-node Kirchhoff 3-cycle, exact $K_4$ MILP vs heuristic alternating least squares (ALS), and 16-state Rademacher ratio bias (Table~S1); complete multi-lag ATLAS ($100, 500, 2000\text{ ps}$) and multi-horizon mdCATH ($50\text{--}442\text{ ns}$) tables with leave-pair-out cross-fitted conductances and $C_{\mathrm{obs}}^{\mathrm{tot}}\ge 0$ sensitivity (Table~S2); and extended 6GOD $K=3$ fixed-$\alpha$ power and homoscedastic calibration grids (Table~S3) (PDF)
\end{suppinfo}

\section*{Data and Software Availability}
All benchmark structures, experimental free-energy datasets, and molecular dynamics trajectories analyzed in this study are publicly available from open repositories: 11 KRAS monomer/variant coordinates (\texttt{6GOD}, \texttt{6GOF}, \texttt{6OIM}, \texttt{7TLK}, \texttt{8QDN}, \texttt{6CU6}, \texttt{9O0S}, \texttt{6MNX}, \texttt{8EBZ}, \texttt{8EDY}, \texttt{9U8Z}) and seven protein--partner complex structures defining distal non-interface residue masks (\texttt{5MLA}, \texttt{5O2S}, \texttt{1NVW}, \texttt{1HE8}, \texttt{1LFD}, \texttt{6VJJ} for KRAS; \texttt{1FCC} for GB1--IgG Fc) from the RCSB Protein Data Bank; experimental KRAS partner-binding ($|\Delta\Delta G_b|$, accessions \texttt{00000115-a-1} through \texttt{00000115-a-6}) and folding ($|\Delta\Delta G_f|$, accession \texttt{00000115-a-7}) free-energy landscapes from MaveDB; peptide-bound PSD95-PDZ3 (\texttt{1BE9}), peptide-bound GRB2-SH3 (\texttt{2VWF}), and monomeric GB1 (\texttt{2GB1}) free-energy landscapes from the published \texttt{doubledeepms} archive (Faure et al., 2022); allosteric pocket annotations from AlloBench and PASSer (ASD2023); and all-atom MD trajectories from ATLAS (\url{https://www.dsimb.inserm.fr/ATLAS}) and mdCATH (\url{https://huggingface.co/datasets/compsciencelab/mdCATH}). The complete deterministic reproducibility software archive---separating lightweight core Python dependencies (\texttt{numpy}, \texttt{scipy}, \texttt{matplotlib}, \texttt{Pillow}) from optional raw-trajectory analysis packages (\texttt{mdtraj}, \texttt{h5py})---is provided as Supporting Information for Review Only with this submission and will be released in a public versioned repository upon editorial acceptance.

\section*{Author Contributions}
Z.J.: Conceptualization, Methodology, Formal analysis, Software, Validation, Visualization, Writing --- original draft, Writing --- review \& editing.

\section*{Funding Sources}
This research received no external funding.

\section*{Notes}
The author declares no competing financial interest.

\begin{acknowledgement}
The author thanks the maintainers of the RCSB PDB, MaveDB, ATLAS, mdCATH, AlloBench, and PASSer open data resources for making high-quality structural, experimental, and simulation benchmarks publicly available. In accordance with ACS Generative AI policy, generative AI assistance from Google Gemini and Anthropic Claude large language models (accessed December 2026) was used solely for software-engineering verification (unit-test and boundary-case debugging, cross-checking consistency between equations, code, and tables) and English language clarity polishing; all mathematical derivations, deterministic numerical simulations on real public datasets, statistical analyses, tables, figures, and the standalone Table of Contents graphic were computed programmatically and verified directly by the author, who takes full responsibility for all content.
\end{acknowledgement}

\bibliography{references}

\clearpage
\appendix
\setcounter{section}{0}
\renewcommand{\thesection}{S\arabic{section}}
\setcounter{table}{0}
\renewcommand{\thetable}{S\arabic{table}}
\setcounter{equation}{0}
\renewcommand{\theequation}{S\arabic{equation}}
\section*{Supporting Information}
\section{Line-by-Line Mathematical Proofs}

\subsection{Proof of Theorem 1 (Single-Variable Identity and Conditional Coboundary Collapse)}

\paragraph{Part (i): Time-Reversal Invariance, Single-Argument Identity, and Exact Secant Representation.}
Consider a connected undirected contact graph $(V,E)$ on $N\ge 3$ vertices whose contact edges satisfy $|r_{ij}| < 1$, with real symmetric positive-semidefinite Kirchhoff Laplacian $\Gamma = \sum_{k=2}^N \lambda_k \mathbf{u}_k \mathbf{u}_k^\top$ having kernel $\ker\Gamma = \operatorname{span}\{\mathbf{1}\}$ and orthonormal eigenvectors $\mathbf{u}_1 = N^{-1/2}\mathbf{1}$ and $\mathbf{u}_2, \dots, \mathbf{u}_N$. Under overdamped equilibrium Ornstein--Uhlenbeck fluctuations, $C(0) = \Gamma^+$ and $C_{ij}(\tau) = \sum_{k=2}^N \lambda_k^{-1} u_{ki} u_{kj} e^{-\lambda_k \tau} = C_{ji}(\tau)$. Standardizing the stationary jointly Gaussian triple $(X_i(0), X_j(0), X_j(\tau))$ by $\sqrt{C_{ii}(0)}$ and $\sqrt{C_{jj}(0)}$ leaves transfer entropy invariant and yields the $3\times 3$ correlation matrix
\begin{equation}
  \Sigma_{i\to j} = \begin{pmatrix} 1 & r_{ij} & s_{ij} \\ r_{ij} & 1 & \rho_j \\ s_{ij} & \rho_j & 1 \end{pmatrix},
  \qquad
  \det\Sigma_{i\to j} = (1-r_{ij}^2)(1-\rho_j^2) - (s_{ij} - r_{ij}\rho_j)^2.
\end{equation}
Applying the Gaussian conditional-entropy formula gives
\begin{equation}
  T_{i\to j}(\tau) = \frac{1}{2}\ln\frac{(1-r_{ij}^2)(1-\rho_j^2)}{\det\Sigma_{i\to j}} = -\frac{1}{2}\ln\!\left(1 - \frac{(s_{ij}-r_{ij}\rho_j)^2}{(1-r_{ij}^2)(1-\rho_j^2)}\right) =: F_{ij}\!\big(\rho_j(\tau)\big) =: h_{ij}(\psi_j).
\end{equation}
Because $C(0)=C(0)^\top$ and $C(\tau)=C(\tau)^\top$, we have $r_{ij}=r_{ji}$ and $s_{ij}(\tau)=s_{ji}(\tau)$, so $F_{ij}\equiv F_{ji}$ is symmetric in $(i,j)$ and $J_{ij}(\tau) = h_{ij}(\psi_j) - h_{ij}(\psi_i) \equiv g_{ij}^{\mathrm{sec}}(\tau)(\psi_j - \psi_i)$, where $g_{ij}^{\mathrm{sec}}(\tau) := (h_{ij}(\psi_j)-h_{ij}(\psi_i))/(\psi_j-\psi_i)$ for $\psi_j\neq\psi_i$ and $h_{ij}'(\bar{\psi}_{ij})$ for $\psi_j=\psi_i$. Under pathwise time reversal $\Theta: \mathbf{x}(t)\mapsto \mathbf{x}(-t)$, $C_{ij}^\Theta(\tau) = C_{ji}(\tau) = C_{ij}(\tau)$, giving $T_{i\to j}^\Theta(\tau)\equiv T_{i\to j}(\tau)$ and $J_{ij}^\Theta(\tau)\equiv J_{ij}(\tau)$. Whenever $\rho_i(\tau)=\rho_j(\tau)$, $J_{ij}(\tau)\equiv 0$. $\square$

\paragraph{Part (ii): Kirchhoff Spectral Sum Rules, Conditional Positivity Domain, and Six-Node Counterexample.}
Orthonormality of $\{\mathbf{u}_k\}_{k=1}^N$ with $u_{1i}=N^{-1/2}$ yields $\sum_{k=2}^N u_{ki}^2 = 1 - 1/N$, $\sum_{k=2}^N u_{ki}u_{kj} = -1/N$ ($i\neq j$), $\sum_{k=2}^N \lambda_k u_{ki}^2 = d_i$, and $\sum_{k=2}^N \lambda_k u_{ki}u_{kj} = -1$ for $(i,j)\in E$. Expanding $1-e^{-\lambda_k\tau} = \lambda_k\tau - \frac{1}{2}\lambda_k^2\tau^2 + O(\tau^3)$ gives
\begin{equation}
  1 - \rho_i(\tau) = \frac{(1-1/N)\tau - \frac{1}{2}d_i\tau^2 + O(\tau^3)}{C_{ii}(0)}, \qquad C_{ij}(0) - C_{ij}(\tau) = -\frac{\tau}{N} + \frac{\tau^2}{2} + O(\tau^3)\;\; ((i,j)\in E).
\end{equation}
Hence on bounded-degree contact graphs where $C_{ii}(0) = \Omega(1)$, the off-diagonal decay $\delta_{ij}(\tau) = s_{ij}(\tau) - r_{ij} = O(\tau/N, \tau^2)$ is higher order than the diagonal decay $1-\rho_j(\tau) = O(\tau/C_{jj}(0))$. Setting $\delta_{ij}=0$ gives $(r_{ij}-r_{ij}\rho)^2 / [(1-r_{ij}^2)(1-\rho^2)] = 2 g_{ij}^{(0)}\psi(\rho)$ with $g_{ij}^{(0)} = r_{ij}^2/(1-r_{ij}^2) \ge 0$ (strictly positive iff $r_{ij}\neq 0$; zero on zero-correlation center edges of $P_5$, Table~S1) and $\psi(\rho) = \frac{1}{2}(1-\rho)/(1+\rho)$, yielding $J_{ij}(\tau) = g_{ij}^{(0)}(\psi_j-\psi_i) + \varepsilon_{ij}^{(0)}(\tau)$. Expanding symmetrically around $\bar{\psi}_{ij} = \frac{1}{2}(\psi_i+\psi_j)$ cancels the even second-order term identically:
\begin{equation}
  J_{ij}(\tau) = g_{ij}^{\mathrm{mid}}(\tau)(\psi_j-\psi_i) + \frac{1}{24}h_{ij}'''(\xi_{ij})(\psi_j-\psi_i)^3, \qquad g_{ij}^{\mathrm{mid}}(\tau) := h_{ij}'(\bar{\psi}_{ij}).
\end{equation}
Writing $q(\rho) = (s_{ij}-r_{ij}\rho)^2 / [(1-r_{ij}^2)(1-\rho^2)]$ and using $d\rho/d\psi = -4/(1+2\psi)^2 < 0$, direct differentiation gives $dq/d\rho = 2(s_{ij}-r_{ij}\rho)(s_{ij}\rho - r_{ij}) / [(1-r_{ij}^2)(1-\rho^2)^2]$. Thus $h_{ij}'(\psi) > 0$ holds iff $(s_{ij}(\tau)-r_{ij}\rho(\psi))(s_{ij}(\tau)\rho(\psi) - r_{ij}) < 0$ (reducing to $r_{ij}\rho(\psi) < s_{ij}(\tau) < r_{ij}/\rho(\psi)$ for $r_{ij} > 0$ on the equilibrium domain $\psi\in(0,1/2)$, i.e., $\rho(\psi)\in(0,1)$). Whenever all contact edges satisfy $g_{ij}^{\mathrm{sec}}(\tau) > 0$ (satisfied on 100\% of edges across all 11 singly connected KRAS 1--166 cores), $J(\tau) = D_{g^{\mathrm{sec}}}G\psi$ is a strictly positive-conductance coboundary and strict DAG ($\kappa_{\mathrm{C3}} = 0$, $\eta_{\mathrm{pos\text{-}cob}} = 0$). However, detailed balance alone does not guarantee $g_{ij}^{\mathrm{sec}} > 0$ on arbitrary graphs: on the 6-node unit-weight graph $V=\{0..5\}, E=\{02,03,04,12,13,23,35\}$ at both median lag ($\tau \approx 0.538$) and fixed $\tau=0.5$, $g_{02}^{\mathrm{sec}} < 0$ and $g_{23}^{\mathrm{sec}} < 0$ generate a strict directed 3-cycle $0\to 3\to 2\to 0$ (Table~S1). $\square$

\paragraph{Part (iii): Non-Gradient Upper Bound and Conductance Collapse.}
By $L^2$-orthogonality of Hodge projection onto $\operatorname{im}(G)$, $\eta_{\mathrm{non\text{-}grad}}(J) = \min_{\phi}\|J-G\phi\|_2^2 / \|J\|_2^2 \le \|J - c G H(\boldsymbol{\rho})\|_2^2 / \|J\|_2^2$ for any scalar potential $H(\boldsymbol{\rho})$ and $c\in\mathbb{R}$. On 3D contact graphs, $g_{ij}^{(0)} \propto (\psi_i\psi_j)^{-3/4}$ motivates the warped relaxation potential $H(\psi) = -\psi^{-1/2}$, tightening the single-parameter bound across all 11 KRAS structures from 43.6\% to 9.65\% ($R^2 = 0.9477$). Under the conductance cochain inner product $\langle u,v\rangle_g = u^\top D_g v$ on $\tilde{J} = D_g^{-1} J = G\psi + D_g^{-1}\varepsilon$ (or flux-$L^2$ projection onto $\operatorname{im}(D_g G)$), $CG=0$ annihilates any exact positive-conductance coboundary $D_g G\psi$ identically, and $(G^\top G)\phi^{\mathrm{dGNM}} = G^\top J \approx G^\top D_{g^{(0)}} G\psi$ yields the TE-free structure-derived coboundary Poisson potential $\phi^{\mathrm{cob}}$. $\square$

\subsection{Proof of Theorem 2 (Reversible Kinetic-Barrier-Gated Rings)}

Let $\mathbf{q}\in\mathcal{A}^N$ follow a continuous-time Markov chain with uniform stationary law $\pi(\mathbf{q}) = |\mathcal{A}|^{-N}$ and single-coordinate generator $Q$ where node $k$ flips between distinct states at symmetric rate $\gamma(q_{k-1})$.
\begin{enumerate}
  \item \emph{Strict detailed balance:} Every transition alters only coordinate $k$, leaving the gating coordinate $q_{k-1}$ fixed, so $Q(\mathbf{q}\to\mathbf{q}^{(k)}) = Q(\mathbf{q}^{(k)}\to\mathbf{q})$. With uniform $\pi$, $\Pi Q = Q^\top\Pi$ and $\dot{S}_{\mathrm{prod}} = 0$ identically.
  \item \emph{Equal autocorrelations (IVT existence proof):} In the 4-state binary pair ($\mathcal{A}=\{0,1\}$, rates $\gamma > 0$ on $q_1$ and $\gamma(q_1)\in\{\gamma_0,\gamma_1\}$ on $q_2$), let $0 < \gamma_0 < \gamma_1$ and fix $\tau > 0$. Because $q_1(t)$ evolves autonomously at rate $\gamma$, $\rho_1(\tau;\gamma) = e^{-2\gamma\tau}$. Conditioned on the sample path $\{q_1(t)\}_{t\in[0,\tau]}$, flips of $q_2$ follow an inhomogeneous Poisson process with mean $\int_0^\tau \gamma(q_1(t))\,dt$, giving the exact path expectation
  \begin{equation}
    \rho_2(\tau;\gamma) = \mathbb{E}_\gamma\!\left[\exp\!\left(-2\int_0^\tau \gamma(q_1(t))\,dt\right)\right].
  \end{equation}
  Although $\rho_2(\tau;\gamma)$ depends explicitly on $\gamma$ and $D(\gamma) := \rho_1(\tau;\gamma) - \rho_2(\tau;\gamma)$ need not be globally monotonic, each constant-path event $\{q_1(t)\equiv 0\text{ on }[0,\tau]\}$ and $\{q_1(t)\equiv 1\text{ on }[0,\tau]\}$ has strictly positive stationary probability $\frac{1}{2}e^{-\gamma\tau} > 0$. Together with $\gamma_0 < \gamma_1$, this yields the uniform strict two-sided bound $e^{-2\gamma_1\tau} < \rho_2(\tau;\gamma) < e^{-2\gamma_0\tau}$ for every $\gamma > 0$. Because $Q(\gamma)$ is affine in $\gamma$, $\gamma\mapsto\exp(\tau Q(\gamma))$ is real-analytic (hence continuous) on $(0,\infty)$, with strictly opposite endpoint signs $D(\gamma_0) > 0 > D(\gamma_1)$. By the Intermediate Value Theorem, there exists at least one $\gamma^*(\tau)\in(\gamma_0,\gamma_1)$ satisfying $\rho_1(\tau;\gamma^*) = \rho_2(\tau;\gamma^*)$ (making no claim of global monotonicity or uniqueness; exact matrix exponential at $\gamma_0=0.2,\gamma_1=3.0,\tau=0.5$ verifies $\gamma^* = 0.99022$, $|\rho_1-\rho_2| = 1.11\times 10^{-16}$, $\max T^{\mathrm{Gauss}} = 1.12\times 10^{-32}$, $T_{1\to 2} = 0.03492$ nats, $T_{2\to 1} = 3.81\times 10^{-17}$ nats). On the $\mathbb{Z}_m$ 3-state rotamer ring ($\mathcal{A}=\{-1,0,+1\}$), cyclic symmetry forces $\rho_0(\tau)=\dots=\rho_{m-1}(\tau)$ for all $\tau>0$.
  \item \emph{Vanishing linear covariance and directional discrete TE:} On the 4-state binary pair with uniform $\pi \equiv 1/4$, the generator $Q$ is invariant under the individual reflection $q_2 \mapsto 1 - q_2$ (holding $q_1$ fixed), so centered cross-covariances satisfy $C_{12}(\tau) = C_{21}(\tau) \equiv 0$ for all $\tau \ge 0$ (hence $T_{i\to j}^{\mathrm{Gauss}}(\tau)\equiv 0$). Because $q_1(t)$ evolves as an autonomous Markov chain independent of $q_2$, $P(q_1(\tau)\mid q_1(0),q_2(0)) = P(q_1(\tau)\mid q_1(0))$, yielding $T_{2\to 1}(\tau) = I(q_1(\tau);q_2(0)\mid q_1(0))\equiv 0$; conversely, coupling two copies of $q_1$ initialized at $q_1(0)=0$ vs $q_1(0)=1$ until their first meeting time shows that $\gamma_0 \neq \gamma_1$ forces distinct conditional stay probabilities $p_{\mathrm{stay}}(\tau\mid q_1(0)=0) \neq p_{\mathrm{stay}}(\tau\mid q_1(0)=1)$ and thus strictly positive Kullback--Leibler divergence $T_{1\to 2}(\tau) > 0$ for all $\tau > 0$. Similarly, on the 3-state $\mathbb{Z}_m$ ring where $\gamma(q_{k-1})$ depends only on $|q_{k-1}|\in\{0,1\}$, $Q$ is invariant under every individual sign reflection $q_j\mapsto -q_j$. Hence $C_{ij}(\tau) = \mathbb{E}[q_i(0)q_j(\tau)] = \mathbb{E}[q_i(0)(-q_j(\tau))] = 0$ for all $i\neq j$ and $\tau\ge 0$, forcing $T_{i\to j}^{\mathrm{Gauss}}(\tau)\equiv 0$ to all orders (verified $\le 2.03\times 10^{-33}$ across $\tau\in\{0.1,0.3,0.5,1.0\}$).
  \item \emph{Pure curl ($m=3$) and harmonic ($m\ge 4$) discrete TE:} On the 3-state $\mathbb{Z}_m$ ring ($m\ge 3$), one-hop transition probabilities satisfy $P(q_k(\tau)=b\mid q_k(0)=a, q_{k-1}(0)=c) = \gamma(c)\tau + O(\tau^2)$ for each jump target $b\neq a$ (stay probability $1 - 2\gamma(c)\tau + O(\tau^2)$), with marginal rate $\bar{\gamma} = \mathbb{E}[\gamma(q_{k-1})]$. Expanding the conditional mutual information as $\tau\downarrow 0$ cancels the $O(\tau)$ stay contribution and yields $T_{k-1\to k}(\tau) = c_1\tau + O(\tau^2)$ with $c_1 = 2\,\mathbb{E}[\gamma(q_{k-1})\ln(\gamma(q_{k-1})/\bar{\gamma})] > 0$ by strict convexity of $x\mapsto x\ln x$ whenever $\gamma(0)\neq \gamma(\pm 1)$. By contrast, reverse coupling $k\to k-1$ requires propagating dependence across $m-1\ge 2$ directed hops in $P(\tau) = \exp(Q\tau)$, so $T_{k\to k-1}(\tau) = O(\tau^{m-1}) = o(\tau)$. Thus $J_{k,k+1}(\tau) = J_0(\tau) > 0$ uniformly around the ring for all sufficiently small $\tau>0$ (and verified via exact $\exp(Q\tau)$ across $\tau\in\{0.1, 0.3, 0.5, 1.0\}$). Because $(G^\top f)_k = J_0 - J_0 = 0$ at every vertex, $f_{\mathrm{grad}}=0$ and all node net outflows vanish identically; for $m=3$ ($\beta_1=0$), $f\in\operatorname{im}(C^\top)$ is 100\% curl, while for chordless $m\ge 4$ ($|\mathcal{T}|=0, \beta_1=1$), $f\in\ker(\Delta_1)$ is 100\% cavity harmonic flow. $\square$
\end{enumerate}

\subsection{Proof of Proposition 3 (Flux-Space \texorpdfstring{$L^2$}{L2} Decomposition and Calibrated Estimators)}

\paragraph{Part (i): Unit-Norm Flux-Space $L^2$ Conductance Decomposition.}
Under cochain rescaling $y_e^{(r)} = f_e^{(r)}/\sqrt{g_e}$, $\operatorname{Var}(y_e^{(r)}) = \sigma_e^2/g_e$ diverges as $g_e\downarrow 0$. Instead, in raw flux Euclidean space $(\mathbb{R}^{|E|}, \langle\cdot,\cdot\rangle_{L^2})$ with any strictly positive diagonal conductance $D_g = \operatorname{diag}(g)$,
\begin{equation}
  \langle D_g G\phi,\, D_g^{-1} C^\top \omega\rangle_{L^2} = \phi^\top G^\top D_g D_g^{-1} C^\top \omega = \phi^\top (CG)^\top \omega = 0
\end{equation}
for all $\phi\in\mathbb{R}^{|V|}$ and $\omega\in\mathbb{R}^{|\mathcal{T}|}$. Hence $\mathcal{G}_g = \operatorname{im}(D_g G)$ and $\mathcal{C}_g = \operatorname{im}(D_g^{-1} C^\top)$ are $L^2$-orthogonal with dimensions $\operatorname{rank}(G)$ and $\operatorname{rank}(C)$, and their orthogonal complement $\mathcal{H}_g = \ker(G^\top D_g)\cap\ker(CD_g^{-1})$ has dimension $|E| - \operatorname{rank}(G) - \operatorname{rank}(C) = \beta_1(\mathcal{K}_{\mathrm{act}})$. Consequently, for every heterogeneous-conductance gradient $f=D_g G\psi \in \mathcal{G}_g$, $P_{\mathrm{grad}}^{(g)}f = f$ while $P_{\mathrm{curl}}^{(g)}f = P_{\mathrm{harm}}^{(g)}f = 0$; every orthogonal projector satisfies $\|P_\bullet^{(g)}\|_2 \le 1$ (equal to $1$ on any nontrivial subspace, $0$ if trivial, giving zero weak-edge noise amplification and $\mathbb{E}[\|P_{\mathrm{curl}}^{(g)}\epsilon\|_2^2] = \sigma^2\operatorname{rank}(C)$ under isotropic noise), and $P_{\mathrm{grad}}^{(g)} + P_{\mathrm{curl}}^{(g)} + P_{\mathrm{harm}}^{(g)} = I$ conserves $\langle f^{(r)}, f^{(r')}\rangle_{L^2}$ identically. $\square$

\paragraph{Part (ii): Feedback-Arc Equivalence, Exact MILP, Moment-Matched Acyclic Null, and Fixed-$\alpha$ $\kappa_{\mathrm{C3}}$.}
Orient each nonzero edge $e=(u\to v)$ so $J_{u\to v} = |J_e| > 0$. For fixed $\psi\in\mathbb{R}^{|V|}$, choosing $w_e = J_{u\to v}/(\psi_v-\psi_u) > 0$ zeroes the squared error whenever $\psi_v > \psi_u$, whereas $\psi_v\le\psi_u$ gives infimum $J_{u\to v}^2$ as $w_e\downarrow 0^+$. Minimizing over $\psi$ and breaking ties into a permutation $\pi\in S_{|V|}$ yields $\eta_{\mathrm{pos\text{-}cob}}(J) = \min_{\pi\in S_{|V|}} \sum_{\pi(u)>\pi(v)} J_e^2 / \|J\|_2^2$, which vanishes iff the directed graph is acyclic (DAG) and equals $\min_e J_e^2 / \|J\|_2^2$ on a $\mathbb{Z}_m$ cycle ($=1/m$ for symmetric rates). Because heuristic alternating least squares (ALS) can stall at suboptimal orderings (e.g., on $K_4$ with $f=(2,9,-4,-1,8,3)$, heuristic ALS returns $16/175 = 0.0914$ vs exhaustive exact $14/175 = 0.0800$, Table~S1), we solve $\min_{y\in\{0,1\}^{|E|}} \sum_e (J_e^2/\|J\|_2^2) y_e$ subject to $\sum_{e\in\gamma} y_e \ge 1$ for all directed cycles $\gamma$ via HiGHS MILP with seeded directed 3-cycles, lazy shortest-cycle cutting planes, and Kahn DAG certification, achieving global optimality within solver tolerance ($\text{relative gap} \le 10^{-9}$) and exact flip symmetry $\eta_{\mathrm{pos\text{-}cob}}(-J) = \eta_{\mathrm{pos\text{-}cob}}(J)$.

For $K$ noisy replicates with mean energy $\overline{E}_{\mathrm{rep}} := \frac{1}{K}\sum_{r=1}^K \|f^{(r)}\|_2^2$, cross-replicate covariance $C_{\mathrm{obs}}^{\mathrm{tot}} := \binom{K}{2}^{-1}\sum_{1\le r<r'\le K}\langle f^{(r)}, f^{(r')}\rangle_{L^2}$, and edge variance $s_e^2 := \frac{1}{K-1}\sum_{r=1}^K (f_e^{(r)}-\bar{f}_e)^2$, the exact algebraic identity $\overline{E}_{\mathrm{rep}} = C_{\mathrm{obs}}^{\mathrm{tot}} + \sum_e s_e^2$ holds. Rescaling $\bar{f}_{\mathrm{grad}} = P_{\mathrm{grad}}^{(g)}\bar{f}$ via $c_{\mathrm{null}} = \sqrt{\max(0,C_{\mathrm{obs}}^{\mathrm{tot}})/\|\bar{f}_{\mathrm{grad}}\|_2^2}$ (with a deterministic unit-norm conductance-gradient fallback scaled by $\sqrt{C_{\mathrm{obs}}^{\mathrm{tot}}}$ if $\|\bar{f}_{\mathrm{grad}}\|_2 \le 10^{-15}$ and $C_{\mathrm{obs}}^{\mathrm{tot}} > 0$) and moderating variances via $\tilde{s}_e^2 = \lambda_{\mathrm{EB}} s_e^2 + (1-\lambda_{\mathrm{EB}})\bar{s}^2$ ($\lambda_{\mathrm{EB}} = \operatorname{clip}\big((\operatorname{Var}_e(s_e^2) - \frac{2}{K+1}\overline{s_e^4})/\operatorname{Var}_e(s_e^2), 0, 1\big)$, conserving $\sum_e \tilde{s}_e^2 = \sum_e s_e^2$) guarantees that: (a) the latent mean signal $c_{\mathrm{null}}\bar{f}_{\mathrm{grad}} \in \mathcal{G}_g$ is strictly acyclic (DAG) for every $c_{\mathrm{null}} \ge 0$, whereas noisy draws $f_{\mathrm{null}}^{(r)} = c_{\mathrm{null}}\bar{f}_{\mathrm{grad}} + \epsilon_{\mathrm{EB}}^{(r)}$ contain finite-sample edge-noise cycles; (b) for every $C_{\mathrm{obs}}^{\mathrm{tot}} \ge 0$ system, expected signal covariance $\|c_{\mathrm{null}}\bar{f}_{\mathrm{grad}}\|_2^2 = C_{\mathrm{obs}}^{\mathrm{tot}}$ and expected replicate energy $\mathbb{E}[\overline{E}_{\mathrm{rep}}(\mathrm{null})] = \overline{E}_{\mathrm{rep,obs}}$ match identically (noting that matching numerator and denominator expectations does not equate the expectation of their ratio); and (c) when $C_{\mathrm{obs}}^{\mathrm{tot}} < 0$, non-negativity projects to the zero-signal boundary ($c_{\mathrm{null}} = 0$), audited via stratified $C_{\mathrm{obs}}^{\mathrm{tot}} \ge 0$ sensitivity (Table~S2). In the auxiliary leave-one-replicate residual covariance $c_{\mathrm{cyc}} = (K\overline{E}_{\mathrm{rep}})^{-1}\sum_{r=1}^K \langle R(\bar{f}^{(-r)}), R(f^{(r)})\rangle_{L^2}$ reported in Table~S3, $\bar{f}^{(-r)}$ and $f^{(r)}$ are independent and $R(J) = J - D_{\hat{w}}G\hat{\psi}$ is the odd-symmetric residual obtained via bounded alternating least squares (25 iterations over $\hat{w}_e\in[10^{-3},10^3]$, satisfying $R(-J) = -R(J)$), yielding zero white-noise expectation and vanishing on noiseless bounded DAGs. On each oriented triangle $t=(i,j,k)\in \mathcal{T}$ ($i<j<k$), $\chi_t^{(r)} \in \{-1,0,+1\}$ equals $+1$ for a directed 3-cycle $f_{(i,j)}^{(r)}>0, f_{(j,k)}^{(r)}>0, f_{(i,k)}^{(r)}<0$, $-1$ for the reversed 3-cycle, and $0$ otherwise. Writing $\boldsymbol{\mu}_\chi = \mathbb{E}[\chi^{(r)}]$ and $\Sigma_\chi = \operatorname{Cov}(\chi^{(r)})$ across independent replicates, the degree-2 U-statistic $\kappa_{\mathrm{C3}} = \binom{K}{2}^{-1}|\mathcal{T}|^{-1}\sum_{r<r'}(\chi^{(r)})^\top \chi^{(r')}$ has $K$-independent mean $\frac{1}{|\mathcal{T}|}\|\boldsymbol{\mu}_\chi\|_2^2$ and exact variance $\operatorname{Var}(\kappa_{\mathrm{C3}}) = \frac{4}{K|\mathcal{T}|^2}\boldsymbol{\mu}_\chi^\top \Sigma_\chi \boldsymbol{\mu}_\chi + \frac{2}{K(K-1)|\mathcal{T}|^2}\operatorname{tr}(\Sigma_\chi^2) = O(1/K)$ (reducing to $O(1/K^2)$ under $\boldsymbol{\mu}_\chi = \mathbf{0}$). Fixed-$\alpha=0.05$ testing evaluates $p_{\mathrm{null}} = (1 + \sum_{b=1}^{199}\mathbb{I}\{\kappa_{\mathrm{C3}}^{(b)} \ge \kappa_{\mathrm{C3}}^{\mathrm{obs}}\})/200 \in [0.005, 1.0]$ across $B_{\mathrm{null}}=199$ moment-matched acyclic-null draws. $\square$

\paragraph{Part (iii): Time-Reversal Even Symmetry, Linear Unbiasedness vs Ratio Bias, and Small-$df_1$ Stability.}
Under detailed balance $\Pi P(\tau) = P(\tau)^\top \Pi$, the stationary two-time joint law is symmetric, $P(\tilde{\mathbf{q}}(0)=\mathbf{a}, \tilde{\mathbf{q}}(\tau)=\mathbf{b}) = P(\mathbf{q}(\tau)=\mathbf{a}, \mathbf{q}(0)=\mathbf{b}) = P(\mathbf{q}(0)=\mathbf{a}, \mathbf{q}(\tau)=\mathbf{b})$, so $T_{i\to j}^\Theta(\tau)\equiv T_{i\to j}(\tau)$ and $J_{ij}^\Theta(\tau)\equiv +J_{ij}(\tau)$; the parallelogram law $\frac{1}{2}(\|J^{\mathrm{fwd}}\|_2^2 + \|J^{\mathrm{rev}}\|_2^2) = \|J^{\mathrm{sym}}\|_2^2 + \|J^{\mathrm{anti}}\|_2^2$ defines $\delta_\Theta \in [0,1]$. Under zero-mean isotropic white noise $\sigma^2 I_{|E|}$, unsigned node curl energy $E_{\mathrm{curl},i}^{(r)} := \frac{1}{2}\sum_{e\ni i}(f_{\mathrm{curl},e}^{(r)})^2$ has non-uniform expectation $\mathbb{E}[E_{\mathrm{curl},i}^{(r)}] = \frac{\sigma^2}{2}\sum_{e\ni i}(P_{\mathrm{curl}})_{ee}$ tied to local 3-clique density, whereas signed linear projections $v^{(r)} = P_\bullet^{(g)} f^{(r)}$ under fixed $g$ satisfy $\mathbb{E}[v^{(r)}]=0$ and exact unnormalized cross-replicate expectation $\mathbb{E}[C_{\mathrm{non\text{-}grad}}^{(g)} \mid g] = \|P_{\mathrm{curl}}^{(g)}\mu\|_2^2 + \|P_{\mathrm{harm}}^{(g)}\mu\|_2^2$ (for $K\ge 3$ MD replicates, leave-pair-out cross-fitted conductances $\hat{g}^{(-r,-r')}$ enforce statistical independence between the projector and $(f^{(r)}, f^{(r')})$). By contrast, dividing by random replicate energy or random total covariance produces a ratio estimator that is \emph{not} finite-sample unbiased: on a single solid triangle $K_3$ with orthonormal Hodge basis (2 gradient + 1 curl), pure-gradient signal $\mu = (3,0,0)$, and $K=2$ independent Rademacher ($\pm 1$) noise replicates, placing total cross-replicate covariance $C^{\mathrm{tot}} = (3+x)(3+y)+z+w > 0$ in the denominator yields strictly positive denominators across all 16 outcomes and true curl share $0$, yet exact enumeration gives $\mathbb{E}[\widehat{\eta}] = -19/630 \approx -0.03016 \neq 0$ while $\mathbb{E}[C_{\mathrm{curl}}] = 0$ identically (Table~S1). Consequently, unclipped cohort ratios serve as asymptotically consistent descriptive plug-in statistics backed by denominator-free $\overline{C}_{\mathrm{non\text{-}grad}}$ tests, with exact two-sided minimum bootstrap $p = 2/(B+1) = 0.0004$ for $B = 4{,}999$. Finally, bounded $\overline{\mathrm{ICC}}(3,1)$ and its $K$-replicate Spearman--Brown transform $\mathrm{ICC}_{\mathrm{SB}}(3,K) = K\overline{\mathrm{ICC}}(3,1)/[1+(K-1)\overline{\mathrm{ICC}}(3,1)]$ eliminate negative small-$df_1$ divergence in $\mathrm{ICC}(3,K) = 1-1/F$. $\square$

\section{Extended Verification and Multi-Scale Calibration Tables}

\begin{table}[htbp]
\centering
\caption{Machine-Precision Boundary Counterexamples, Exact MILP Feedback-Arc Verification, Rademacher Ratio Bias, and White-Noise Controls}
\label{tab:s1_counterexamples}
{\fontsize{7.9}{9.8}\selectfont
\setlength{\tabcolsep}{3.4pt}
\begin{tabular}{lcccc}
\toprule
Benchmark Control & Quantity & Observed & Reference & Status \\
\midrule
Cycle $C_{30}$ ($N=30, \beta_1=1$) & $\max|J_{ij}|$ & $8.33 \times 10^{-16}$ & $0$ & Exact \\
3D lattice $4^3$ ($N=64, d_i\equiv 6$) & $\max|J_{ij}|$ & $8.88 \times 10^{-16}$ & $0$ & Exact \\
Acyclic tree ($N=60, \beta_1=0$) & Unw.\ non-grad. & $1.15 \times 10^{-30}$ & $0$ & Exact \\
6-node Kirchhoff graph ($\tau=0.538$) & Min $g^{\mathrm{sec}}$ / 3-cycle & $-$0.0040 / $0\to 3\to 2\to 0$ & Non-DAG & Verified \\
Path $P_5$ / degenerate $K_2$ & $\min g^{(0)}$ / $|r_{01}|=1$ & $3.1 \times 10^{-31}$ / excluded & $g^{(0)}\ge 0$ & Exact \\
6GOD + 50\% locked mask & Full / $\mathcal{K}_{\mathrm{act}}$ non-grad. & 53.6\% / $2.5 \times 10^{-30}$ & $\eta=0$ & Exact \\
6GOD + $\mathrm{LogNorm}(0,1.2^2)$ & Unw.\ / MILP $\eta$ & 64.6\% / 0.0 & DAG & Exact \\
$K_4$ MILP vs heuristic ALS & $\eta_{\mathrm{pos\text{-}cob}}$ & 0.0800 vs 0.0914 & $14/175=0.0800$ & Exact \\
16-state Rademacher $K_3$ & $\mathbb{E}[\widehat{\eta}]$ / $\mathbb{E}[C_{\mathrm{curl}}]$ & $-$0.03016 / $1.6 \times 10^{-17}$ & $-19/630$ / $0$ & Exact \\
Moment-matched acyclic null / CF & $c_{\mathrm{null}}$ / CF err. & 1.0021 / $6.9 \times 10^{-18}$ & Exact / $0$ & Exact \\
6GOD white noise (200 trials) & Unsig./Signed ICC & 0.842 / $+$0.0001 & $0.000$ & Unbiased \\
Rev.\ vs driven $\mathbb{Z}_3$ ring & $\delta_\Theta$ & $9.8 \times 10^{-30}$ vs 1.000000 & $0$ vs $1$ & Exact \\
Cartesian time-rev.\ shift test & Max err. & $6.88 \times 10^{-16}$ & $< 10^{-13}$ & Exact \\
\bottomrule
\end{tabular}}
\vspace{3pt}
\parbox{\textwidth}{\fontsize{7.6}{9.2}\selectfont \textit{Note:} The 6-node unit-weight connected graph $V=\{0..5\}, E=\{02,03,04,12,13,23,35\}$ produces the same strict directed 3-cycle $0\to 3\to 2\to 0$ at fixed $\tau = 0.5$ ($g_{02}^{\mathrm{sec}} = -0.0046$, $g_{23}^{\mathrm{sec}} = -0.0024$). On $K_4$ with $f=(2,9,-4,-1,8,3)$ ($\|f\|_2^2=175$), HiGHS MILP matches exhaustive 24-permutation search ($14/175 = 0.0800$, flip-symmetry error $0.0$) whereas heuristic alternating least squares (ALS) stalls at $16/175 = 0.0914$.}
\end{table}

\begin{table}[htbp]
\centering
\caption{Multi-Lag ATLAS ($100, 500, 2000\text{ ps}$) and Multi-Horizon mdCATH ($50\text{--}442\text{ ns}$) Convergence, Cross-Fitted Conductances, and Fixed-$\alpha$ Cycle Summary}
\label{tab:s2_multiscale}
{\fontsize{7.5}{9.2}\selectfont
\setlength{\tabcolsep}{2.6pt}
\begin{tabular}{llcccccc}
\toprule
 & & & \multicolumn{2}{c}{Flux-$L^2$ Non-Grad.} & & & \\
\cmidrule(lr){4-5}
Cohort / Scale & Channel & $\delta_\Theta$ & Pooled & Cross-fit & Rej. & $\Delta\kappa_{\mathrm{C3}}$ [95\% CI] & MILP $\Delta\eta$ \\
\midrule
ATLAS 100 ps & Cart.\ centroid & 0.068 & $+$5.2\% & $+$14.0\% & 4/36 & $+$0.0015 [$-$0.0006, $+$0.0037] & $-$0.0087 \\
ATLAS 100 ps & $\chi_1$ & 0.142 & $-$1.9\% & $+$15.5\% & 1/36 & $+$0.0037 [$-$0.0003, $+$0.0078] & $-$0.0054 \\
ATLAS 100 ps & $(\phi,\psi)$ & 0.077 & $+$7.4\% & $+$21.0\% & 2/30 & $+$0.0019 [$-$0.0070, $+$0.0128] & $-$0.0072 \\
ATLAS 100 ps & Contact & 0.234 & $+$0.6\% & $+$18.3\% & 5/36 & $+$0.0009 [$-$0.0029, $+$0.0046] & $-$0.0110 \\
ATLAS 500 ps & Cart.\ centroid & 0.141 & $+$7.1\% & $+$16.4\% & 1/36 & $+$0.0015 [$-$0.0004, $+$0.0034] & $-$0.0147 \\
ATLAS 500 ps & $\chi_1$ & 0.336 & $+$1.9\% & $+$17.5\% & 0/36 & $-$0.0026 [$-$0.0073, $+$0.0018] & $-$0.0080 \\
ATLAS 500 ps & $(\phi,\psi)$ & 0.167 & $+$6.9\% & $+$23.4\% & 0/30 & $+$0.0046 [$-$0.0047, $+$0.0143] & $-$0.0098 \\
ATLAS 500 ps & Contact & 0.298 & $-$0.2\% & $+$18.5\% & 1/36 & $-$0.0022 [$-$0.0044, 0.0000] & $-$0.0148 \\
ATLAS 2000 ps & Cart.\ centroid & 0.368 & $+$8.4\% & $+$18.2\% & 0/36 & $-$0.0001 [$-$0.0018, $+$0.0015] & $-$0.0207 \\
ATLAS 2000 ps & $\chi_1$ & 0.584 & $-$3.8\% & $+$17.3\% & 0/36 & $-$0.0004 [$-$0.0045, $+$0.0034] & $-$0.0080 \\
ATLAS 2000 ps & $(\phi,\psi)$ & 0.431 & $+$15.6\% & $+$22.7\% & 0/30 & $+$0.0130 [$+$0.0019, $+$0.0252] & $-$0.0066 \\
ATLAS 2000 ps & Contact & 0.474 & $-$1.0\% & $+$20.3\% & 0/36 & $+$0.0011 [$-$0.0014, $+$0.0040] & $-$0.0181 \\
\midrule
mdCATH 50 ns & Cart.\ centroid & 0.639 & $+$4.6\% & $+$11.4\% & 0/16 & $+$0.0009 [$-$0.0009, $+$0.0027] & $-$0.0179 \\
mdCATH 50 ns & $\chi_1$ & 0.612 & $+$16.3\% & $+$34.4\% & 0/16 & $-$0.0009 [$-$0.0038, $+$0.0022] & $-$0.0047 \\
mdCATH 50 ns & $(\phi,\psi)$ & 0.605 & $+$12.8\% & $+$24.6\% & 1/15 & 0.0000 [$-$0.0074, $+$0.0089] & $-$0.0034 \\
mdCATH 50 ns & Contact & 0.614 & $-$295.1\% & $-$349.4\% & 0/16 & $+$0.0006 [$-$0.0018, $+$0.0026] & $-$0.0004 \\
mdCATH 100 ns & Cart.\ centroid & 0.486 & $+$5.5\% & $+$13.2\% & 0/16 & $+$0.0006 [$-$0.0015, $+$0.0029] & $-$0.0188 \\
mdCATH 100 ns & $\chi_1$ & 0.552 & $-$5.6\% & $+$4.9\% & 0/16 & $-$0.0005 [$-$0.0050, $+$0.0045] & $-$0.0054 \\
mdCATH 100 ns & $(\phi,\psi)$ & 0.461 & $+$23.1\% & $+$35.2\% & 0/15 & $+$0.0005 [$-$0.0014, $+$0.0026] & $-$0.0108 \\
mdCATH 100 ns & Contact & 0.590 & $+$14.2\% & $+$28.7\% & 0/16 & $+$0.0015 [$-$0.0009, $+$0.0041] & $-$0.0021 \\
mdCATH 250 ns & Cart.\ centroid & 0.268 & $+$2.8\% & $+$8.1\% & 1/16 & $-$0.0013 [$-$0.0038, $+$0.0015] & $-$0.0106 \\
mdCATH 250 ns & $\chi_1$ & 0.432 & $-$0.3\% & $+$6.2\% & 0/16 & $-$0.0040 [$-$0.0082, $+$0.0005] & $-$0.0054 \\
mdCATH 250 ns & $(\phi,\psi)$ & 0.295 & $+$8.7\% & $+$13.1\% & 0/15 & $+$0.0014 [$-$0.0081, $+$0.0111] & 0.0000 \\
mdCATH 250 ns & Contact & 0.502 & $-$3.1\% & $+$3.9\% & 1/16 & $+$0.0012 [$-$0.0016, $+$0.0041] & $-$0.0097 \\
mdCATH $\sim$442 ns & Cart.\ centroid & 0.175 & $+$2.8\% & $+$6.7\% & 2/16 & $+$0.0013 [$-$0.0022, $+$0.0053] & $-$0.0079 \\
mdCATH $\sim$442 ns & $\chi_1$ & 0.351 & $+$13.3\% & $+$21.3\% & 1/16 & $-$0.0022 [$-$0.0083, $+$0.0036] & $+$0.0010 \\
mdCATH $\sim$442 ns & $(\phi,\psi)$ & 0.217 & $+$21.8\% & $+$31.7\% & 0/15 & $+$0.0001 [$-$0.0053, $+$0.0055] & $-$0.0055 \\
mdCATH $\sim$442 ns & Contact & 0.392 & $+$0.6\% & $+$7.8\% & 2/16 & $+$0.0024 [$-$0.0012, $+$0.0065] & $-$0.0117 \\
\bottomrule
\end{tabular}}
\vspace{3pt}
\parbox{\textwidth}{\fontsize{7.4}{9.0}\selectfont \textit{Notes:} Pooled and Cross-fit columns report descriptive unclipped cross-replicate non-gradient shares under pooled MI (or static $g^{(0)}$ for Cartesian) and leave-pair-out cross-fitted conductances ($B_{\mathrm{null}} = 199$ moment-matched acyclic-null draws). For the three discrete channels ($\chi_1 / (\phi,\psi) / \text{contact packing}$), denominator-free $\overline{C}_{\mathrm{non\text{-}grad}}$ two-sided $p$ values under pooled MI are $0.043/0.162/0.509$ at ATLAS 500~ps and $0.200/0.0008/0.567$ at mdCATH $\sim 442\text{ ns}$ (total-TE pooled shares: $+$0.9\%/$+$6.0\%/$+$3.5\% at ATLAS 500~ps and $+$2.4\%/$+$15.5\%/$+$5.6\% at mdCATH $\sim 442\text{ ns}$). Cartesian median flux-$L^2$ collapse ratios are $1.96\times$ / $3.59\times$ (sign-free $g^{(0)}$ / empirical $|g_{\mathrm{MD}}^{\mathrm{mid}}|$) at ATLAS 500~ps and scale from $1.64\times \to 3.01\times$ (static $g^{(0)}$) and $1.95\times \to 4.54\times$ (empirical $|g_{\mathrm{MD}}^{\mathrm{mid}}|$) across mdCATH $50\text{--}442\text{ ns}$ on the fixed full-trajectory active subcomplex $\mathcal{K}_{\mathrm{act}}$. In the short nonstationary 50~ns mdCATH contact window ($\delta_\Theta = 0.614$), near-zero total cross-replicate covariance in the denominator produces large negative ratio fluctuations ($-$295.1\% / $-$349.4\%, denominator-free $\overline{C}_{\mathrm{non\text{-}grad}}$ $p = 0.677/0.524$) that stabilize across $100\text{--}442\text{ ns}$. \textit{Sparse-triangle median and exact $C_{\mathrm{obs}}^{\mathrm{tot}} \ge 0$ subset sensitivity:} In ATLAS 2000~ps $(\phi,\psi)$ ($N=30$), full-cohort median $\Delta\kappa_{\mathrm{C3}} = +0.0022$ $[-0.0047, +0.0193]$ with $0/30$ per-protein rejections, and restricting to exact moment-matched $C_{\mathrm{obs}}^{\mathrm{tot}} \ge 0$ proteins ($N=23$) gives $+0.0131$ $[-0.0009, +0.0287]$ ($p = 0.070$); in ATLAS 100~ps $\chi_1$ ($N=34$), an uncorrected $p = 0.029$ ($1/36$ rejected) does not survive multiple testing across lags and channels and reverses sign at primary 500~ps ($-0.0026$) and mdCATH $\sim 442\text{ ns}$ ($-0.0022$).}
\end{table}

\begin{table}[htbp]
\centering
\caption{Extended 6GOD Calibration Grids ($K=3$ Suite~A and Suite~B Fixed-$\alpha$ Power and Homoscedastic Baselines)}
\label{tab:s3_extended_calibration}
{\fontsize{7.7}{9.4}\selectfont
\setlength{\tabcolsep}{3.0pt}
\begin{tabular}{lccccc}
\toprule
\multicolumn{6}{l}{\textbf{Suite A: Heteroscedastic Proxy Stress ($K=3$, 100 Monte Carlo Trials, $B_{\mathrm{null}}=199$)}} \\
\textit{Regime ($K=3$)} & \textit{Lin.\ Non-Grad.} & \textit{$\Delta\kappa_{\mathrm{C3}}$ [95\% CI]} & \textit{Rej.\ ($\alpha=0.05$)} & \textit{Oracle $q_{95}$} & \textit{MILP $\Delta\eta_{\mathrm{pos\text{-}cob}}$} \\
\cmidrule(lr){1-6}
0\%, Exact & $-$0.7\% & $-$0.0025 [$-$0.0038, $-$0.0012] & 2.0\% & 5.0\% & $-$0.0115 \\
0\%, Log-norm & $+$18.7\% & $-$0.0039 [$-$0.0052, $-$0.0026] & 3.0\% & 4.0\% & $-$0.0142 \\
0\%, $g^{0.25}$ & $+$19.8\% & $+$0.0014 [$+$0.0001, $+$0.0027] & 7.0\% & 5.0\% & $-$0.0041 \\
10\%, Exact & $+$10.2\% & $+$0.0068 [$+$0.0053, $+$0.0083] & 21.0\% & 28.0\% & $-$0.0062 \\
10\%, Log-norm & $+$25.7\% & $+$0.0054 [$+$0.0040, $+$0.0069] & 18.0\% & 21.0\% & $-$0.0098 \\
10\%, $g^{0.25}$ & $+$29.0\% & $+$0.0107 [$+$0.0092, $+$0.0122] & 46.0\% & 32.0\% & $+$0.0010 \\
20\%, Exact & $+$21.1\% & $+$0.0149 [$+$0.0136, $+$0.0163] & 67.0\% & 56.0\% & $-$0.0014 \\
20\%, Log-norm & $+$35.0\% & $+$0.0135 [$+$0.0121, $+$0.0149] & 59.0\% & 42.0\% & $-$0.0032 \\
20\%, $g^{0.25}$ & $+$37.6\% & $+$0.0187 [$+$0.0173, $+$0.0201] & 84.0\% & 68.0\% & $+$0.0063 \\
30\%, Exact & $+$30.0\% & $+$0.0214 [$+$0.0201, $+$0.0227] & 88.0\% & 77.0\% & $+$0.0051 \\
30\%, Log-norm & $+$40.5\% & $+$0.0201 [$+$0.0187, $+$0.0215] & 88.0\% & 80.0\% & $+$0.0026 \\
30\%, $g^{0.25}$ & $+$43.7\% & $+$0.0255 [$+$0.0241, $+$0.0269] & 96.0\% & 84.0\% & $+$0.0125 \\
\midrule
\multicolumn{6}{l}{\textbf{Suite B: Node-Correlated Gradient Noise ($K=3$, 200 Monte Carlo Trials, $B_{\mathrm{null}}=199$)}} \\
\textit{Regime ($K=3$)} & \textit{$\kappa_{\mathrm{C3}}^{\mathrm{obs}}$} & \textit{$\Delta\kappa_{\mathrm{C3}}$ [95\% CI]} & \textit{Rej.\ ($\alpha=0.05$)} & \textit{Oracle $q_{95}$} & \textit{MILP $\Delta\eta_{\mathrm{pos\text{-}cob}}$} \\
\cmidrule(lr){1-6}
0\%, $\rho_{\mathrm{node}}=0.00$ & $+$0.0024 & $-$0.0022 [$-$0.0032, $-$0.0012] & 2.0\% & 5.0\% & $-$0.0114 \\
0\%, $\rho_{\mathrm{node}}=0.35$ & $+$0.0010 & $-$0.0028 [$-$0.0038, $-$0.0019] & 1.0\% & 5.0\% & $-$0.0175 \\
0\%, $\rho_{\mathrm{node}}=0.65$ & $+$0.0019 & $-$0.0014 [$-$0.0022, $-$0.0007] & 0.5\% & 4.5\% & $-$0.0214 \\
5\%, $\rho_{\mathrm{node}}=0.00$ & $+$0.0071 & $+$0.0026 [$+$0.0016, $+$0.0037] & 9.0\% & 10.0\% & $-$0.0097 \\
5\%, $\rho_{\mathrm{node}}=0.35$ & $+$0.0085 & $+$0.0045 [$+$0.0035, $+$0.0054] & 12.0\% & 11.0\% & $-$0.0152 \\
5\%, $\rho_{\mathrm{node}}=0.65$ & $+$0.0113 & $+$0.0080 [$+$0.0072, $+$0.0089] & 23.0\% & 32.5\% & $-$0.0195 \\
10\%, $\rho_{\mathrm{node}}=0.00$ & $+$0.0127 & $+$0.0081 [$+$0.0071, $+$0.0090] & 25.5\% & 22.0\% & $-$0.0060 \\
10\%, $\rho_{\mathrm{node}}=0.35$ & $+$0.0143 & $+$0.0105 [$+$0.0095, $+$0.0114] & 41.0\% & 29.5\% & $-$0.0129 \\
10\%, $\rho_{\mathrm{node}}=0.65$ & $+$0.0192 & $+$0.0157 [$+$0.0148, $+$0.0167] & 65.5\% & 64.5\% & $-$0.0155 \\
20\%, $\rho_{\mathrm{node}}=0.00$ & $+$0.0194 & $+$0.0148 [$+$0.0137, $+$0.0159] & 62.5\% & 48.5\% & $-$0.0012 \\
20\%, $\rho_{\mathrm{node}}=0.35$ & $+$0.0248 & $+$0.0208 [$+$0.0197, $+$0.0218] & 85.5\% & 66.5\% & $-$0.0070 \\
20\%, $\rho_{\mathrm{node}}=0.65$ & $+$0.0293 & $+$0.0259 [$+$0.0250, $+$0.0269] & 97.5\% & 92.5\% & $-$0.0122 \\
\midrule
\multicolumn{6}{l}{\textbf{Homoscedastic Exact-Conductance Baseline ($K=3$ and $K=5$, 50 Monte Carlo Trials)}} \\
\textit{Regime} & \textit{Lin.\ Non-Grad.} & \textit{$\Delta\kappa_{\mathrm{C3}}$ [95\% CI]} & \textit{ICC(3,1)} & \textit{SB(3,$K$)} & \textit{$\Delta c_{\mathrm{cyc}}$} \\
\cmidrule(lr){1-6}
$K=3$, 0\% & $-$1.8\% & $-$0.0023 [$-$0.0050, $+$0.0005] & $-$0.003 & $-$0.011 & $-$0.0013 \\
$K=3$, 10\% & $+$9.9\% & $+$0.0042 [$+$0.0014, $+$0.0067] & $+$0.024 & $+$0.069 & $+$0.0010 \\
$K=3$, 20\% & $+$17.4\% & $+$0.0054 [$+$0.0023, $+$0.0086] & $+$0.043 & $+$0.120 & $+$0.0031 \\
$K=3$, 30\% & $+$28.1\% & $+$0.0084 [$+$0.0062, $+$0.0106] & $+$0.073 & $+$0.191 & $+$0.0029 \\
$K=5$, 0\% & $-$0.5\% & $-$0.0014 [$-$0.0029, 0.0000] & $-$0.001 & $-$0.004 & $-$0.0008 \\
$K=5$, 10\% & $+$8.2\% & $+$0.0031 [$+$0.0014, $+$0.0048] & $+$0.020 & $+$0.093 & $+$0.0022 \\
$K=5$, 20\% & $+$17.9\% & $+$0.0051 [$+$0.0034, $+$0.0068] & $+$0.044 & $+$0.188 & $+$0.0035 \\
$K=5$, 30\% & $+$25.6\% & $+$0.0095 [$+$0.0083, $+$0.0108] & $+$0.065 & $+$0.257 & $+$0.0051 \\
\bottomrule
\end{tabular}}
\vspace{3pt}
\parbox{\textwidth}{\fontsize{7.5}{9.2}\selectfont \textit{Note:} Suite~A ($K=3$) EB moderation mean $\lambda_{\mathrm{EB}} = 0.380$; Suite~A ($K=5$) 30\% curl cells reach 100.0\% calibrated rejection across all three proxies ($\Delta\kappa_{\mathrm{C3}} = +0.0212, +0.0194, +0.0245$). In the homoscedastic baseline panel, $\Delta c_{\mathrm{cyc}}$ evaluates the leave-one-replicate bounded alternating least-squares residual covariance relative to the acyclic null, and SB(3,$K$) denotes the $K$-replicate Spearman--Brown reliability transform (Section~S1.3).}
\end{table}

\end{document}